\RequirePackage{fix-cm}
\documentclass[twocolumn,epjc3]{svjour3}

\smartqed
\RequirePackage{graphicx}
\usepackage{amsmath,amssymb,amsfonts}
\RequirePackage[numbers,sort&compress]{natbib}
\RequirePackage[colorlinks,citecolor=blue,urlcolor=blue,linkcolor=blue]{hyperref}

\usepackage{bm}
\usepackage{booktabs}
\usepackage{xcolor}
\usepackage{eso-pic}

\journalname{Eur. Phys. J. C}

\newcommand{\Mpl}{M_{\mathrm{P}}}
\newcommand{\cE}{\mathcal{E}}
\newcommand{\cB}{\mathcal{B}}
\newcommand{\cG}{\mathcal{G}}
\newcommand{\cA}{\mathcal{A}}
\newcommand{\cD}{\mathcal{D}}
\newcommand{\kh}{k_{\mathrm{h}}}
\providecommand{\rot}{}\renewcommand{\rot}{\operatorname{rot}}
\renewcommand{\div}{\operatorname{div}}
\newcommand{\rhoEM}{\rho_{\mathrm{EM}}}

\makeatletter
\newcommand{\applabel}[1]{\begingroup\edef\@currentlabel{\@Alph\c@section}\label{#1}\endgroup}
\makeatother

\newenvironment{articlestatement}[1]{\par\addvspace{\medskipamount}\small\noindent\textbf{#1}\enspace\ignorespaces}{\par}

\begin{document}

\AddToShipoutPictureBG*{\AtPageUpperLeft{\raisebox{-1.5cm}{\makebox[\paperwidth][r]{MS-TP-26-34\hspace*{1.8cm}}}}}

\title{Gauge-field production in hybrid inflation with kinetic coupling}
\titlerunning{Gauge-field production in hybrid inflation}

\author{Anastasia V. Lysenko\thanksref{e1,addr1,addr2}
        \and
        Oleksandr O. Sobol\thanksref{addr1,addr3}
        \and
        Stanislav I. Vilchinskii\thanksref{addr1,addr4}
}
\authorrunning{A. V. Lysenko et al.}

\thankstext{e1}{e-mail: lysenkoktp@knu.ua}

\institute{Physics Faculty, Taras Shevchenko National University of Kyiv, 64/13, Volodymyrska Str., 01601 Kyiv, Ukraine \label{addr1}
            \and
            Astronomical Observatory, Taras Shevchenko National University of Kyiv, 3, Observatorna Str., 02000 Kyiv, Ukraine \label{addr2}
           \and
           Institute for Theoretical Physics, University of M\"{u}nster, Wilhelm-Klemm-Stra{\ss}e 9, 48149 M\"{u}nster, Germany \label{addr3}
           \and
           D\'{e}partement de Physique Th\'{e}orique and Center for Astroparticle Physics, Universit\'{e} de Gen\`{e}ve, 24 quai Ernest Ansermet, 1211 Gen\`{e}ve 4, Switzerland \label{addr4}
}

\date{Received: date / Accepted: date}

\maketitle

\begin{abstract}
We study the production of an Abelian gauge field kinetically coupled to both the inflaton and the waterfall field of hybrid inflation through an exponential coupling function. We describe the backreaction of the produced field within the gradient expansion formalism and cross-check it against the mode-by-mode solution. We determine the region of the coupling constants free of the strong-coupling problem and show that, inside it, the gauge field is produced in two ways: slowly along the inflationary valley through the coupling to the inflaton and in a short burst at the end of the waterfall transition through the coupling to the waterfall field. In the valley, the model behaves in the same way as single-field inflation with the kinetic coupling: backreaction slows down the inflaton and delays the onset of the waterfall. Nevertheless, the total duration of inflation may become not only longer but also shorter, by about one $e$-folding for two of our benchmark points. This happens because the duration of the waterfall is determined by the amplitude with which the waterfall field enters the tachyonic stage. This amplitude changes when the friction delays the critical point by shifting the phase of the decaying oscillations of the waterfall field in the valley. The analysis applies equally to the photon and to any other Abelian gauge field whose mass is negligible compared to the Hubble parameter during inflation, e.g., a light dark photon.

\end{abstract}

\section{Introduction}\label{sec:intro}

Magnetic fields are observed in virtually all gravitationally bound structures in the Universe \cite{Kronberg:1993vk,Grasso:2000wj,Widrow:2002ud,Giovannini:2003yn,Kandus:2010nw,Durrer:2013pga,Subramanian:2015lua,Vachaspati:2020blt}. In galaxies and galaxy clusters, their typical strength is $0.1$--$10\,\mu$G, and their coherence length extends up to tens of kiloparsecs \cite{Carilli:2001hj,Govoni:2004as,Bernet:2008qp,Vallee:2011zz,Feretti:2012vk,Beck:2015jta,Vacca:2018rta}. Moreover, there is growing evidence that the voids of the large-scale structure are also magnetized. Indeed, the nonobservation of the secondary GeV cascade emission from distant TeV blazars implies a lower bound on the intergalactic magnetic field, $B\gtrsim 10^{-17}$--$10^{-15}$\,G, which depends on the assumptions about the source activity and the coherence length of the field \cite{Neronov:2010gir,Tavecchio:2010mk,Ando:2010rb,Dolag:2010ni,Taylor:2011bn,Vovk:2011aa,Dermer:2010mm,Caprini:2015gga,Fermi-LAT:2018jdy,AlvesBatista:2021sln,MAGIC:2022piy,HESS:2023zwb}. On the other hand, magnetic fields coherent on megaparsec scales cannot exceed the nanogauss level. This upper bound follows from the anisotropies and the ionization history of the cosmic microwave background (CMB) \cite{Planck:2015zrl,Sutton:2017jgr,Paoletti:2018uic}, from the Faraday rotation measures of extragalactic sources \cite{Blasi:1999hu,Carretti:2022fqk}, and from the hotspot in the arrival directions of ultra-high-energy cosmic rays \cite{Bray:2018ipq,Neronov:2021xua}. Primordial fields with a strength of order $0.1$\,nG before recombination were even invoked in order to alleviate the Hubble tension \cite{Jedamzik:2020krr}.

The origin of these magnetic fields remains an open problem (see Refs.~\cite{Grasso:2000wj,Kandus:2010nw,Durrer:2013pga,Subramanian:2015lua,Vachaspati:2020blt} for a review). Galactic and cluster fields can be amplified from tiny seeds by different types of dynamo \cite{Brandenburg:2004jv}, while the seeds themselves may be produced by astrophysical batteries during structure formation \cite{Kulsrud:1996km} or reionization \cite{Gnedin:2000ax}. However, such mechanisms can hardly explain the fields that fill the voids, since the very large correlation length of the latter points toward a cosmological origin. Once generated, a primordial magnetic field evolves during the radiation-dominated era under the combined action of the expansion of the Universe and magnetohydrodynamic turbulence \cite{Banerjee:2004df,Brandenburg:2017neh} and can later serve as a seed for the fields in collapsed objects. Several classes of primordial scenarios were proposed in the literature. First, magnetic fields can be generated at cosmological phase transitions \cite{Hogan:1983zz,Quashnock:1988vs,Vachaspati:1991nm,Enqvist:1993np,Baym:1995fk,Sigl:1996dm,Ahonen:1997wh,Hindmarsh:1997tj,Kahniashvili:2012uj}; since these mechanisms are causal, the correlation length of the resulting fields is bounded by the horizon size at the transition. Second, they can emerge during reheating and preheating \cite{Bassett:2000aw,Finelli:2000sh,Calzetta:2001cf,Kobayashi:2014sga,Fujita:2016qab}, including tachyonic preheating after low-scale hybrid inflation \cite{Diaz-Gil:2007fch,Diaz-Gil:2008raf}. Finally, they can be produced during inflation itself (see the seminal papers \cite{Turner:1987bw,Ratra:1991bn, Garretson:1992vt}).

Inflation \cite{Starobinsky:1980te,Guth:1980zm,Linde:1981mu,Albrecht:1982wi,Linde:1983gd} is the earliest stage of the cosmological evolution accessible to observations. It stretches quantum fluctuations to superhorizon scales and generates the primordial scalar \cite{Mukhanov:1981xt,Mukhanov:1982nu,Hawking:1982cz,Guth:1982ec,Starobinsky:1982ee,Bardeen:1983qw} and tensor \cite{Grishchuk:1974ny,Starobinsky:1979ty,Rubakov:1982df,Fabbri:1983us,Abbott:1984fp} perturbations. The former seeded the CMB anisotropies \cite{Planck:2018jri,AtacamaCosmologyTelescope:2025nti,SPT-3G:2025bzu} and the large-scale structure \cite{Reid:2009xm,Cabass:2022wjy}, whereas the latter form a stochastic gravitational-wave background, which is so far only constrained from above \cite{BICEP:2021xfz,Tristram:2021tvh}. Magnetic fields produced in the same way naturally acquire the largest possible correlation length. However, the Maxwell action is conformally invariant, and the vacuum fluctuations of a conformally invariant field are not amplified in the conformally flat Friedmann-Lema\^{\i}tre-Robertson-Walker (FLRW) background \cite{Parker:1968mv}. Therefore, the conformal invariance must be broken, e.g., by the nonminimal coupling of the gauge field to curvature \cite{Turner:1987bw} or by the trace anomaly \cite{Dolgov:1993vg}, by the kinetic coupling $f^2(\phi)F_{\mu\nu}F^{\mu\nu}$ to the inflaton or to another evolving scalar field \cite{Ratra:1991bn,Bamba:2003av,Martin:2007ue,Subramanian:2009fu}, or by the axial coupling $I(\phi)F_{\mu\nu}\tilde F^{\mu\nu}$, which, in addition, generates helical fields \cite{Garretson:1992vt,Anber:2006xt,Anber:2009ua,Durrer:2010mq,Caprini:2014mja,Adshead:2016iae}.

Although the gauge field is usually identified with the electromagnetic one, the same mechanism applies to any Abelian gauge field. In particular, a light dark photon kinetically coupled to the inflaton can be produced during inflation and contribute to dark matter \cite{Lysenko:2025sdo}. In this case, the strong-coupling problem concerns the gauge coupling of the dark sector, and the observational bounds on magnetic fields do not apply. The results of the present paper do not depend on which Abelian gauge field is considered, as long as its mass is much smaller than the Hubble parameter during inflation and, therefore, does not affect the transverse modes.

The kinetic coupling model, which is the subject of the present paper, has been extensively studied in the literature, and several generic problems were identified. If the coupling function increases during inflation, the effective electric charge $e/f$ is extremely large at early times, and the theory is out of perturbative control (the so-called strong-coupling problem). If the coupling function decreases, the electric component of the field is strongly enhanced, and its energy density may dominate over that of the inflaton (the backreaction problem) \cite{Demozzi:2009fu,Kanno:2009ei,Fujita:2012rb}. Further constraints follow from the curvature perturbations and non-Gaussianities sourced by the gauge field \cite{Barnaby:2012tk,Bonvin:2011dt,Suyama:2012wh,Fujita:2014sna,Ferreira:2014hma} and from the Schwinger production of charged particles in the strong inflationary electric field, which increases the conductivity of the medium and damps the field \cite{Kobayashi:2014zza,Frob:2014zka,Hayashinaka:2016qqn,Banyeres:2018aax,Kitamoto:2018htg,Sobol:2018djj,Sobol:2019xls,Domcke:2019qmm,Fujita:2022fwc,vonEckardstein:2024tix}. Different ways to relax these constraints were proposed, e.g., nonmonotonic (sawtooth) coupling functions, low-scale inflation, and a prolonged reheating stage or a combination of kinetic and axial couplings \cite{Ferreira:2013sqa,Tasinato:2014fia,Green:2015fss,Sharma:2017eps,Sharma:2018kgs,Kobayashi:2019uqs,Shtanov:2020gjp,Talebian:2020drj,Bamba:2020qdj,Maity:2021qps,Tripathy:2021sfb,Sasaki:2022rat,Li:2022yqb,Yanagihara:2023qvx}. Nevertheless, model-independent analyses show that the fields generated during inflation remain strongly constrained \cite{Green:2015fss,Shtanov:2020gjp}, and the choice of a suitable coupling function is itself a nontrivial problem \cite{Tripathy:2021sfb}.

When the produced field becomes strong enough to affect the background, the problem becomes essentially nonlinear. Indeed, the modes of the gauge field do not evolve independently any more, since each of them influences the evolution of the inflaton and the Hubble parameter, which, in turn, determine the amplification of all other modes. This backreaction regime has been studied most thoroughly for the axial coupling, where the gauge field acts as an additional source of friction for the inflaton and can sustain inflation on steep potentials \cite{Anber:2009ua,Barnaby:2010vf,Barnaby:2011qe,Notari:2016npn,Jimenez:2017cdr,Domcke:2018eki,Domcke:2020zez,Peloso:2022ovc,Garcia-Bellido:2023ser,vonEckardstein:2023gwk,Barbon:2025wjl,Sobol:2026nfh}. Its quantitative description requires either lattice simulations \cite{Adshead:2015pva,Cuissa:2018oiw,Caravano:2022epk,Figueroa:2023oxc,Figueroa:2024rkr,Sharma:2024nfu} or semianalytical methods that go beyond the mode-by-mode treatment. One of the latter is the gradient expansion formalism (GEF) \cite{Sobol:2019xls,Sobol:2020lec,Gorbar:2021rlt}, which replaces the infinite set of mode equations with a chain of ordinary differential equations for bilinear electromagnetic functions in position space. It was applied to the kinetic and axial couplings, the Schwinger effect and chirality production, dark-photon production, and the strong backreaction regime of axion inflation, including the generation of gravitational waves \cite{Gorbar:2021ajq,Durrer:2023rhc,vonEckardstein:2023gwk,Gorbar:2023zla,Domcke:2023tnn,Lysenko:2025pse,Lysenko:2025sdo,vonEckardstein:2025oic,vonEckardstein:2025elq,vonEckardstein:2025jug,Sobol:2026nfh} (see also the stochastic approach of Refs.~\cite{Talebian:2020drj,Fujita:2022fit} and the analysis of scalar perturbations in the presence of gauge fields in Ref.~\cite{Durrer:2024ibi}).

Gauge-field production during inflation, mainly in the context of magnetogenesis, has been studied for many specific realizations of inflation, including the Starobinsky model \cite{Vilchinskii:2017qul,Savchenko:2018pdr}, Higgs inflation \cite{Das:2010ywa,Sobol:2021jag,Kamarpour:2019vnh}, the mixed Higgs-Starobinsky model \cite{Durrer:2022emo}, natural inflation \cite{Kamarpour:2018ckk}, $\alpha$-attractors \cite{Marino:2026nah}, and axion--SU(2) inflation \cite{Brandenburg:2024awd}. In most of these studies, inflation is driven by a single scalar field; even in the Higgs-Starobinsky model, which contains two scalar degrees of freedom, the evolution proceeds along a valley of the potential and is described by one effective field \cite{Durrer:2022emo}. However, to the best of our knowledge, one of the best-known multifield scenarios, hybrid inflation \cite{Linde:1991km,Linde:1993cn,Copeland:1994vg,Dvali:1994ms,Lyth:1998xn}, has not been considered in this context.

In hybrid inflation, the inflaton $\phi$ slowly rolls along a valley of the potential, while the second, so-called waterfall, field $\sigma$ is trapped at the origin. When $\phi$ falls below a critical value, the waterfall field becomes tachyonic, rapidly rolls to one of its true minima, and terminates inflation; after that, the energy is released through tachyonic preheating \cite{Felder:2000hj,Felder:2001kt,Copeland:2002ku,Garcia-Bellido:2002fsq}. The dynamics of the waterfall and its imprint on the curvature perturbation, including the possible formation of primordial black holes, have been extensively studied \cite{Garcia-Bellido:1996mdl,Clesse:2008pf,Clesse:2010iz,Fonseca:2010nk,Gong:2010zf,Lyth:2010zq,Kodama:2011vs,Abolhasani:2011yp,Mulryne:2011ni,Martin:2011ib,Bugaev:2011wy,Lyth:2012yp,Clesse:2015wea,Kawasaki:2015ppx,Tada:2023fvd}. Recently, the model was embedded into the framework of cosmological attractors compatible with the CMB data \cite{Kallosh:2022ggf,Braglia:2022phb}. Vector fields kinetically coupled to the inflaton were considered in hybrid inflation as a source of the statistical anisotropy of curvature perturbations generated during inflation and at its end \cite{Yokoyama:2008xw,Abolhasani:2013bpa}, similarly to anisotropic inflation \cite{Watanabe:2009ct}, and magnetic fields produced at preheating after electroweak-scale hybrid inflation were studied in Refs.~\cite{Diaz-Gil:2007fch,Diaz-Gil:2008raf}. However, the production of gauge fields in hybrid inflation with the kinetic coupling to both scalar fields and the impact of their backreaction on the two-stage dynamics have not been analyzed. This provides the main motivation for the present study.

In the present paper, we consider the simplest hybrid potential and couple the Abelian gauge field to both scalar fields through the kinetic function $f(\phi,\sigma)$, which reduces to the Ratra form \cite{Ratra:1991bn} along the valley and tends to unity in the true vacuum. In contrast to the single-field case, the two-field nature of the model leads to qualitatively new features. First, the coupling function depends on two fields that evolve on very different time scales: $\phi$ slowly moves along the valley, while $\sigma$ grows fast at the waterfall. Second, the backreaction of the gauge field acts on both scalar fields. Third, the duration of inflation is the sum of the time spent in the valley and the duration of the waterfall, and the latter depends on the state of the waterfall field at the critical point. As we will see below, the last feature is the reason why backreaction, which acts in the valley as friction exactly as in single-field models, does not necessarily prolong hybrid inflation. In order to follow the coupled dynamics, we generalize the GEF to the case of two scalar fields and verify it against the mode-by-mode solution.

This paper is organized as follows. In Sect.~\ref{sec:model}, we formulate the model and derive the equations of motion. The GEF and the mode-by-mode approach are described in Sect.~\ref{sec:GEF}. In Sect.~\ref{sec:numerics}, we present the numerical results: the background dynamics, the region of the parameter space free of strong coupling and the onset of backreaction in it, the benchmark solutions in the regimes without backreaction, at its onset, and with strong backreaction, and the impact of backreaction on the duration of inflation. Section~\ref{sec:conclusions} is devoted to conclusions. In Appendices~\ref{app:boundary} and~\ref{app:formulas}, we derive the boundary terms of the GEF and give the explicit expressions for the horizon scale. The numerical implementation and its validation are described in Appendix~\ref{app:numerics}.

Throughout the paper, we use natural units and set $\hbar=c=1$; $\Mpl=(8\pi G)^{-1/2}$ is the reduced Planck mass. We assume that the spacetime is described by the spatially flat FLRW metric
\begin{align}
    ds^2 &= g_{\mu\nu}\, dx^\mu dx^\nu = dt^2 - a^2(t)\, \delta_{ij}\, dx^i dx^j \nonumber\\
    &= a^2(\eta)\left(d\eta^2 - \delta_{ij}\,dx^i dx^j \right),
    \label{eq:FLRW}
\end{align}
where $a$ is the scale factor, $t$ is the cosmic time, and $\eta$ is the conformal time; Greek indices run over spacetime coordinates and Latin indices over spatial ones. An overdot denotes the derivative with respect to $t$, $H=\dot a/a$ is the Hubble parameter, and $N=\ln a$ is the number of $e$-foldings counted from the beginning of the numerical evolution.

\section{Model}\label{sec:model}

In this section, we formulate the model and derive its equations of motion. We consider two real scalar fields, the inflaton $\phi$ and the waterfall field $\sigma$, minimally coupled to gravity, and an Abelian gauge field $A_\mu$ kinetically coupled to them. The action of the model reads
\begin{align}
	S=\int d^{4}x\,\sqrt{-g}\, \Big[&{-}\frac{\Mpl^2}{2}R+\frac{1}{2}g^{\mu\nu}\partial_{\mu}\phi\,\partial_{\nu}\phi \nonumber\\
	&+ \frac{1}{2}g^{\mu\nu}\partial_{\mu}\sigma\,\partial_{\nu}\sigma - V(\phi, \sigma) \nonumber\\
	&-\frac{1}{4}f^{2}(\phi,\sigma)F_{\mu\nu}F^{\mu\nu} \Big],
	\label{eq:action}
\end{align}
where $g=\det[g_{\mu\nu}]$, $R$ is the Ricci scalar, $V(\phi,\sigma)$ is the potential of the scalar fields, $f(\phi,\sigma)$ is the kinetic coupling function, and $F_{\mu\nu}=\partial_{\mu}A_{\nu}-\partial_{\nu}A_{\mu}$ is the gauge-field strength tensor.

For the scalar sector, we take the original potential of hybrid inflation \cite{Linde:1991km,Linde:1993cn},
\begin{equation}
\label{eq:V}
V(\phi, \sigma) = \frac{1}{4\lambda} \left(M^2 - \lambda\sigma^2\right)^2 + \frac{m^2}{2}\phi^2 + \frac{g^2}{2}\phi^2\sigma^2 ,
\end{equation}
which has a valley along $\sigma=0$ for $|\phi|>\phi_c\equiv M/g$ and two degenerate minima at $\phi=0$, $\sigma=\pm\sigma_{\min}$, $\sigma_{\min}\equiv M/\sqrt{\lambda}$, where $V=0$. The coupling function is chosen in the form
\begin{equation}
\label{eq:f}
	   f(\phi, \sigma)=\exp\!\Big(c_{1}\frac{\phi}{\Mpl}\Big)\,\exp\!\Big(c_{2}\,\frac{\sigma^{2}-\sigma_{\min}^{2}}{\Mpl^{2}}\Big),
\end{equation}
where $c_1$ and $c_2$ are dimensionless constants. The first factor has the Ratra form \cite{Ratra:1991bn}, while the second one is the simplest function of the waterfall field that respects the $\sigma\to-\sigma$ symmetry of the potential. Both factors are normalized so that $f\to1$ in the true vacuum, where the standard Maxwell Lagrangian is recovered.

Varying action \eqref{eq:action} with respect to $\phi$ and $\sigma$, we obtain the equations of motion for the scalar fields,
\begin{align}
	&\frac{1}{\sqrt{-g}}\,\partial_{\mu} \left[\sqrt{-g}\, g^{\mu\nu}\,\partial_{\nu}\phi \right] + \frac{\partial V}{\partial\phi} \nonumber\\
	&\qquad + \frac{f}{2}\frac{\partial f}{\partial\phi}\,F_{\mu\nu}F^{\mu\nu} =0,
	\label{eq:EL-phi}\displaybreak[0]\\
	&\frac{1}{\sqrt{-g}}\,\partial_{\mu} \left[\sqrt{-g}\, g^{\mu\nu}\,\partial_{\nu}\sigma \right] + \frac{\partial V}{\partial\sigma} \nonumber\\
	&\qquad + \frac{f}{2}\frac{\partial f}{\partial\sigma}\,F_{\mu\nu}F^{\mu\nu} =0,
	\label{eq:EL-sigma}
\end{align}
while the variation with respect to $A_\mu$ yields the Maxwell equations, which are supplemented by the Bianchi identity,
\begin{align}
	&\frac{1}{\sqrt{-g}}\,\partial_{\mu}\left[\sqrt{-g}\,f^{2}F^{\mu\nu} \right]=0,\nonumber\\
	&\frac{1}{\sqrt{-g}}\,\partial_{\mu}\left[\sqrt{-g}\,\tilde{F}^{\mu\nu} \right] = 0.
	\label{eq:Maxwell-cov}
\end{align}
Here, $\tilde{F}^{\mu\nu}=\frac{1}{2}\eta^{\mu\nu\alpha\beta}F_{\alpha\beta}$ is the dual field tensor, $\eta^{\mu\nu\alpha\beta}=\varepsilon^{\mu\nu\alpha\beta}/\sqrt{-g}$, and $\varepsilon^{\mu\nu\alpha\beta}$ is the totally antisymmetric Levi-Civita symbol with $\varepsilon^{0123}=+1$. The energy--momentum tensor of the matter fields has the form
\begin{align}
	T_{\mu\nu}={}&\partial_{\mu}\phi\,\partial_{\nu}\phi+\partial_{\mu}\sigma\,\partial_{\nu}\sigma- f^{2}\,g^{\alpha\beta}F_{\mu\alpha}F_{\nu\beta} \nonumber\\
	&-g_{\mu\nu}\bigg[\frac{1}{2}\partial_{\alpha}\phi\,\partial^{\alpha}\phi + \frac{1}{2}\partial_{\alpha}\sigma\,\partial^{\alpha}\sigma \nonumber\\
	&\qquad\quad - V(\phi, \sigma) - \frac{1}{4}f^{2}F_{\alpha\beta}F^{\alpha\beta}  \bigg].
	\label{eq:Tmunu}
\end{align}

We assume that the Universe is quasi-neutral and w ork in the Coulomb gauge, $A_0=0$, $\partial_i A^i=0$, in which $A_\mu=(0,-\bm{A})$. The electric and magnetic fields measured by a comoving observer are defined as follows:
\begin{equation}
	\label{eq:EB-def}
	    \bm{E}=\frac{1}{a}\,\partial_{t}\bm{A}, \qquad \bm{B}=-\frac{1}{a^{2}}\,\rot\bm{A},
\end{equation}
so that the nonvanishing components of the field tensor and its dual are
\begin{alignat}{2}
	F_{0i}&=-aE^{i},&\qquad F_{ij}&=a^{2}\epsilon_{ijk}B^{k},\nonumber\\
	\tilde{F}_{0i}&=-aB^{i},&\qquad\tilde{F}_{ij}&=-a^{2}\epsilon_{ijk}E^{k},
	\label{eq:F-comp}
\end{alignat}
and $F_{\mu\nu}F^{\mu\nu}=-2(\bm{E}^2-\bm{B}^2)$. Note that the overall sign of $\bm E$ and $\bm B$ is a matter of convention and drops out of all bilinear quantities used below. The scalar fields are treated as spatially homogeneous classical fields, while the gauge field is a quantum field whose bilinear combinations enter the background equations through their vacuum expectation values $\langle\dots\rangle$. In terms of $\bm E$ and $\bm B$, Eqs.~\eqref{eq:Maxwell-cov} take the form
\begin{align}
	\label{eq:Maxwell-E}
	\dot{\bm{E}}+2 H \bm{E}-\frac{1}{a}\, \rot \bm{B} + 2\,\frac{\dot{f}}{f}\,\bm{E}&=0,\\
	\label{eq:Maxwell-B}
	\dot{\bm{B}}+2 H \bm{B}+\frac{1}{a}\,\rot\bm{E}&=0,\\
	\label{eq:Maxwell-div}
	\div \bm{E}=0,\qquad\div \bm{B}&=0,
\end{align}
where, since $f$ depends on time through both scalar fields,
\begin{equation}
	\label{eq:fdot}
	\frac{\dot{f}}{f}=\frac{1}{f} \Big( \frac{\partial f}{\partial \phi}\, \dot{\phi} + \frac{\partial f}{\partial \sigma}\, \dot{\sigma} \Big)=\frac{c_1}{\Mpl}\,\dot\phi+\frac{2c_2}{\Mpl^2}\,\sigma\dot\sigma .
\end{equation}
The Klein-Gordon equations \eqref{eq:EL-phi} and \eqref{eq:EL-sigma} become
\begin{align}
	\ddot{\phi}+3H\dot{\phi}+\frac{\partial V}{\partial \phi}&=\frac{1}{f}\frac{\partial f}{\partial\phi}\,f^2\langle \bm{E}^{2}-\bm{B}^{2} \rangle \nonumber\\
	&=\frac{c_1}{\Mpl}\,f^2\langle \bm{E}^{2}-\bm{B}^{2} \rangle,
	\label{eq:KG-phi}\displaybreak[0]\\
	\ddot{\sigma}+3H\dot{\sigma}+\frac{\partial V}{\partial \sigma}&=\frac{1}{f}\frac{\partial f}{\partial\sigma}\,f^2\langle \bm{E}^{2}-\bm{B}^{2} \rangle \nonumber\\
	&=\frac{2c_2\,\sigma}{\Mpl^2}\,f^2\langle \bm{E}^{2}-\bm{B}^{2} \rangle .
	\label{eq:KG-sigma}
\end{align}
The total energy density is given by the $00$ component of tensor \eqref{eq:Tmunu},
\begin{align}
	\rho&=T_{0}^{\ 0}=\frac{1}{2}\dot{\phi}^{2}+\frac{1}{2}\dot{\sigma}^{2}+V(\phi,\sigma) + \rhoEM,\nonumber\\
	\rhoEM&=\rho_E+\rho_B=\frac{f^{2}}{2}\langle \bm{E}^{2}+\bm{B}^{2} \rangle,
	\label{eq:rho}
\end{align}
and determines the expansion rate through the Friedmann equation,
\begin{align}
	H^{2}&=\frac{\rho}{3 \Mpl^{2}},\nonumber\\
	\dot H&=-\frac{1}{2\Mpl^2}\Big(\dot\phi^2+\dot\sigma^2+\frac{4}{3}\,\rhoEM\Big).
	\label{eq:Friedmann}
\end{align}
Inflation lasts as long as $\epsilon_H\equiv-\dot H/H^2<1$.

Combining Eqs.~\eqref{eq:Maxwell-E} and \eqref{eq:Maxwell-B}, we obtain the energy balance of the electromagnetic subsystem,
\begin{equation}
	\label{eq:energy-balance}
	\dot\rho_{\mathrm{EM}}+4H\rhoEM=-\frac{\dot f}{f}\,f^2\langle \bm{E}^{2}-\bm{B}^{2} \rangle,
\end{equation}
whose right-hand side is, up to the sign, the work done on the scalar fields by the forces on the right-hand sides of Eqs.~\eqref{eq:KG-phi} and \eqref{eq:KG-sigma}. Equations \eqref{eq:KG-phi}--\eqref{eq:energy-balance} already show the main structural difference from the single-field case. The gauge field acts on the scalar fields with the force
\begin{align}
	\bm{\mathcal{F}}_{\mathrm{BR}}&=f^2\langle \bm{E}^{2}-\bm{B}^{2} \rangle\,\nabla_{\!(\phi,\sigma)}\ln f \nonumber\\
	&=\Big(\frac{c_1}{\Mpl},\,\frac{2c_2\sigma}{\Mpl^2}\Big)\,f^2\langle \bm{E}^{2}-\bm{B}^{2} \rangle
	\label{eq:BRforce}
\end{align}
directed along the gradient of $\ln f$ in field space. The energy balance \eqref{eq:energy-balance} constrains only the projection of this force onto the field velocity $(\dot\phi,\dot\sigma)$: whenever the electromagnetic energy grows faster than it is diluted by the expansion, this projection is negative, i.e., it is a friction force. In a single-field model, the force has no other component. In a two-field model, the force, in general, also has a component transverse to the trajectory, which does no work but bends the trajectory; near $\sigma=0$, it acts on the waterfall field as a shift of its effective mass. However, as we will see in Sect.~\ref{sec:duration}, the main difference from the single-field case lies elsewhere: even a purely dissipative backreaction does not necessarily prolong hybrid inflation.

Finally, let us formulate the condition for the absence of the strong-coupling problem. The latter does not arise if the effective gauge coupling, which scales as $1/f$, never exceeds its present value, i.e., if
\begin{equation}
	\label{eq:SC}
	f(\phi(t),\sigma(t))\ge 1\qquad\text{for all } t \text{ during inflation.}
\end{equation}
The implications of this condition for the parameters $c_1$ and $c_2$ are discussed in Sect.~\ref{sec:SCregion}. The method that we use to compute the vacuum expectation values in the background equations is described in the next section.

\section{Gradient expansion formalism}\label{sec:GEF}

In this section, we describe the GEF for the model with two scalar fields and the mode-by-mode approach used to verify it.

\subsection{Bilinear functions and the chain of equations}

The system of equations to be solved consists of the Friedmann equation \eqref{eq:Friedmann}, the Klein-Gordon equations \eqref{eq:KG-phi} and \eqref{eq:KG-sigma}, and the Maxwell equations \eqref{eq:Maxwell-E}--\eqref{eq:Maxwell-div}. In the absence of backreaction, it is convenient to decompose the gauge field into Fourier modes, which evolve independently on a given background, and to obtain the energy densities by integrating over the spectrum. However, this mode-by-mode approach becomes impractical when the produced field cannot be neglected in Eqs.~\eqref{eq:KG-phi}--\eqref{eq:Friedmann}, since the background then depends on the whole spectrum at every moment. The GEF \cite{Sobol:2019xls,Sobol:2020lec,Gorbar:2021rlt,Lysenko:2025pse} was developed precisely for this case. Following Ref.~\cite{Sobol:2020lec}, we introduce the set of bilinear functions
\begin{align}
	\cE^{(n)}&=\frac{f^{2}}{a^{n}}\,\langle \bm{E}\cdot \rot^{n} \bm{E}  \rangle ,\\
	\cG^{(n)}&=-\frac{f^{2}}{a^{n}}\,\langle \bm{E}\cdot \rot^{n} \bm{B}  \rangle,\\
	\cB^{(n)}&=\frac{f^{2}}{a^{n}}\,\langle \bm{B}\cdot \rot^{n} \bm{B}  \rangle ,
	\label{eq:EGB-def}
\end{align}
where $n=0,1,2,\dots$, and the products of noncommuting operators are assumed to be symmetrized. These functions are defined in position space and include the contributions of all physically relevant modes at once. The quantities that enter the background equations are the lowest-order members of this set,
\begin{align}
	\rho_{E}=\tfrac12\,\cE^{(0)},\ \  \rho_{B}=\tfrac12\,\cB^{(0)},\ \  f^2\langle \bm{E}^{2}\!-\!\bm{B}^{2} \rangle=\cE^{(0)}\!-\!\cB^{(0)} .
	\label{eq:rhoEB-GEF}
\end{align}
Since the kinetic coupling does not violate parity, $\cE^{(2n+1)}=\cB^{(2n+1)}=\cG^{(2n)}=0$. Using the Maxwell equations \eqref{eq:Maxwell-E} and \eqref{eq:Maxwell-B} and integrating by parts under the spatial average, we obtain the following chain of equations:
\begin{align}
	&\dot{\cE}^{(n)} + (n+4)H\,\cE^{(n)} + 2\,\frac{\dot{f}}{f}\,\cE^{(n)} +2\,\cG^{(n+1)} \nonumber\\
	&\qquad=\big[\dot{\cE}^{(n)}\big]_{b}\,,
	\label{eq:GEF-E}\displaybreak[0]\\
	&\dot{\cG}^{(n)} +(n+4)H\, \cG^{(n)}-\cE^{(n+1)}+\cB^{(n+1)} \nonumber\\
	&\qquad=\big[\dot{\cG}^{(n)}\big]_{b}\,,
	\label{eq:GEF-G}\displaybreak[0]\\
	&\dot{\cB}^{(n)} + (n+4)H\,\cB^{(n)}-2\,\frac{\dot{f}}{f}\,\cB^{(n)}-2\,\cG^{(n+1)} \nonumber\\
	&\qquad=\big[\dot{\cB}^{(n)}\big]_{b}\,.
	\label{eq:GEF-B}
\end{align}
The equations of order $n$ contain the functions of order $n+1$; therefore, the chain is infinite and has to be truncated (see Sect.~\ref{sec:truncation}).

The terms on the right-hand sides of Eqs.~\eqref{eq:GEF-E}--\eqref{eq:GEF-B} are the so-called boundary terms. Their origin is the following. The vacuum expectation values in Eq.~\eqref{eq:EGB-def} are formally divergent, and the contribution of the modes deep inside the horizon, which remain in the vacuum state, has to be discarded. Therefore, the bilinear functions are defined so that they include only the modes with momenta $k<\kh(t)$, where $\kh(t)$ is the momentum of the mode that undergoes the tachyonic instability at the moment $t$. As follows from the mode equation \eqref{eq:mode-eq} given below,
\begin{align}
	\kh(t)&=\max_{t'\le t}\Big[a(t')H(t')\sqrt{|\varsigma(t')|}\Big],\nonumber\\
	\varsigma&=\frac{\ddot{f}+H\dot{f}}{fH^{2}} ,
	\label{eq:kh}
\end{align}
where the maximum over the preceding evolution guarantees that the modes that have once become unstable are not removed from the system. During inflation, $\kh$ grows, and new modes continuously enter the region $k<\kh$; the corresponding flux through the boundary of this region is described by the boundary terms. The latter are determined by the mode functions at the moment of horizon crossing, when the gauge field is still close to the Bunch-Davies vacuum \cite{Bunch:1978yq}. For the purely kinetic coupling, they have the form \cite{Sobol:2020lec}
\begin{align}
    \big[\dot{\cE}^{(2n)}\big]_{b}&=\frac{d\ln \kh}{dt}\,\frac{1}{16\pi H}\left(\frac{\kh}{a}\right)^{2n+5}\big|e^{i\pi\mu/2}\big|^{2} \nonumber\\
    &\quad\times\bigg|\Big(1-\frac{\tfrac12+f_{1}}{\mu}\Big)H^{(1)}_{\mu+1}(x_{\mathrm h}) \nonumber\\
    &\qquad\quad -\Big(1+\frac{\tfrac12+f_{1}}{\mu}\Big)H^{(1)}_{\mu-1}(x_{\mathrm h}) \bigg|^{2},
	\label{eq:bound-E}\displaybreak[0]\\
    \big[\dot{\cG}^{(2n+1)}\big]_{b}&=  \frac{d\ln \kh}{dt}\,\frac{1}{8\pi H}\left(\frac{\kh}{a}\right)^{2n+6}\big|e^{i\pi\mu/2}\big|^{2} \nonumber\\
    &\quad\times\Re\Big\{ H^{(1)*}_{\mu}(x_{\mathrm h})\Big[\Big(1-\frac{\tfrac12+f_{1}}{\mu}\Big)H^{(1)}_{\mu+1}(x_{\mathrm h}) \nonumber\\
    &\qquad\quad -\Big(1+\frac{\tfrac12+f_{1}}{\mu}\Big)H^{(1)}_{\mu-1}(x_{\mathrm h}) \Big] \Big\},
    \label{eq:bound-G}\displaybreak[0]\\
    \big[\dot{\cB}^{(2n)}\big]_{b}&=\frac{d\ln \kh}{dt}\, \frac{1}{4\pi H}\left(\frac{\kh}{a}\right)^{2n+5} \nonumber\\
    &\quad\times\left|e^{i\pi\mu/2}H^{(1)}_{\mu}(x_{\mathrm h})\right|^{2},
    \label{eq:bound-B}
\end{align}
where $H^{(1)}_\mu$ is the Hankel function of the first kind and
\begin{equation}
	\label{eq:mu-def}
	x_{\mathrm h}=\frac{\kh}{aH},\qquad \mu=\sqrt{\frac{1}{4}+\varsigma},\qquad f_{1}=\frac{\dot{f}}{fH}.
\end{equation}
Note that $\mu$ is defined in terms of $\varsigma$ itself rather than its absolute value; for $\varsigma<-1/4$, it is imaginary, and the factor $|e^{i\pi\mu/2}|^2$ ensures the correct normalization of the mode function. The time derivatives of $f$ in $\varsigma$ and $f_1$ are computed taking into account the dependence on both scalar fields and, through $\ddot\phi$ and $\ddot\sigma$, the backreaction terms in Eqs.~\eqref{eq:KG-phi} and \eqref{eq:KG-sigma}; the explicit expressions are given in Appendix~\ref{app:formulas}. The derivation of Eqs.~\eqref{eq:bound-E}--\eqref{eq:bound-B} is outlined in Appendix~\ref{app:boundary}.

\subsection{Truncation procedure}\label{sec:truncation}

For large $n$, functions \eqref{eq:EGB-def} are dominated by the modes with the largest momenta, i.e., by those that have just crossed the horizon, $k\simeq\kh(t)$. Since $X^{(n+1)}$ differs from $X^{(n-1)}$ by two spatial derivatives and the factor $a^{-2}$, one can truncate the chain at some order $n_{\max}$ by setting
\begin{align}
	&X^{(n_{\max}+1)}\approx\left(\frac{\kh}{a}\right)^{2}X^{(n_{\max}-1)},\nonumber\\
	&X\in\{\cE,\cB,\cG\}.
	\label{eq:truncation}
\end{align}
As a result, we get a finite system of ordinary differential equations for $a$, $\phi$, $\sigma$, $\kh$, and the bilinear functions of orders $n\le n_{\max}$. This system is solved numerically, and $n_{\max}$ is increased until the result does not depend on it any more.

\subsection{Mode-by-mode solution}\label{sec:MbM}

In order to verify the GEF, we also solve the Maxwell equations mode by mode on the background obtained from the GEF. For this purpose, we decompose the quantized vector potential as follows:
\begin{align}
	\hat{\bm A}(t,\bm{x})&=\int\frac{d^{3}k}{(2\pi)^{3/2}\,f(t)}\sum_{\lambda=\pm} \nonumber\\
	&\qquad\Big[\bm{\epsilon}^{\lambda}(\bm{k})\,\hat{a}_{\bm{k},\lambda}\,\cA_{\lambda}(t,k)\,e^{i\bm{k}\cdot\bm{x}}+\text{h.c.}\Big],
	\label{eq:A-quant}
\end{align}
where $\cA_{\lambda}(t,k)$ are the mode functions of the canonically normalized field, $\hat a_{\bm k,\lambda}$ and $\hat a^\dagger_{\bm k,\lambda}$ are the annihilation and creation operators, which satisfy the commutation relation $[\hat{a}_{\bm{k},\lambda},\hat{a}_{\bm{q},\lambda'}^{\dagger}]=\delta^{(3)}(\bm{k}-\bm{q})\,\delta_{\lambda\lambda'}$, and $\bm{\epsilon}^{\pm}(\bm k)$ are the circular polarization vectors with the properties
\begin{align}
	&\bm{\epsilon}^{\lambda}\cdot\bm{\epsilon}^{\lambda'*}=\delta^{\lambda\lambda'},\qquad\bm{k}\cdot\bm{\epsilon}^{\lambda}=0,\nonumber\\
	&i\bm{k}\times\bm{\epsilon}^{\lambda}=\lambda k\,\bm{\epsilon}^{\lambda},\nonumber\\
	&\sum_{\lambda=\pm}\epsilon^{\lambda}_{i}\,\epsilon^{\lambda*}_{j}=\delta_{ij}-\frac{k_{i}k_{j}}{k^{2}} .
	\label{eq:pol}
\end{align}
The mode functions satisfy the equation
\begin{equation}
	\label{eq:mode-eq}
	\ddot{\cA}_{\lambda}+H\dot{\cA}_{\lambda}+\left[\frac{k^{2}}{a^{2}}-\frac{\ddot{f}+H\dot{f}}{f}\right] \cA_{\lambda} =0,
\end{equation}
with the Bunch-Davies initial condition $\cA_\lambda\simeq e^{-ik\eta}/\sqrt{2k}$ deep inside the horizon. For $\varsigma>0$, the expression in square brackets changes its sign at $k=aH\sqrt{|\varsigma|}$, which determines the horizon-crossing scale \eqref{eq:kh}. For numerical purposes, it is convenient to introduce the auxiliary function
\begin{equation}
	\label{eq:D-def}
	\cD_{\lambda}(t,k)=\frac{f a}{k}\,\frac{\partial}{\partial t} \Big( \frac{\cA_{\lambda}}{f}\Big) ,
\end{equation}
in terms of which Eq.~\eqref{eq:mode-eq} is equivalent to the first-order system
\begin{equation}
	\label{eq:AD-system}
	\dot{\cA}_{\lambda} =\frac{k}{a}\,\cD_{\lambda}+\frac{\dot{f}}{f}\,\cA_{\lambda},\qquad
	\dot{\cD}_{\lambda} =-\frac{k}{a}\,\cA_{\lambda}-\frac{\dot{f}}{f}\,\cD_{\lambda}.
\end{equation}
The spectral decompositions of the bilinear functions have the form
\begin{align}
	\label{eq:spec-E}
	\cE^{(n)}&=\sum_{\lambda=\pm}\int_{0}^{\kh}\frac{d k}{k}\, \lambda^{n}\,\frac{k^{n+5}}{2\pi^{2}a^{n+4}}\,|\cD_{\lambda}|^{2},\\
	\label{eq:spec-G}
	\cG^{(n)}&=\sum_{\lambda=\pm}\int_{0}^{\kh}\frac{d k}{k}\, \lambda^{n+1}\,\frac{k^{n+5}}{2\pi^{2}a^{n+4}}\,\Re\big[\cA_{\lambda}^{*}\cD_{\lambda} \big], \\
	\label{eq:spec-B}
	\cB^{(n)}&=\sum_{\lambda=\pm}\int_{0}^{\kh}\frac{d k}{k}\, \lambda^{n}\,\frac{k^{n+5}}{2\pi^{2}a^{n+4}}\,|\cA_{\lambda}|^{2},
\end{align}
so that, in particular,
\begin{align}
	\rho_{E}&=\frac{1}{4\pi^{2}}\int_{0}^{\kh}\!dk\,\frac{k^{4}}{a^{4}}\sum_{\lambda=\pm}|\cD_{\lambda}|^{2},\nonumber\\
	\rho_{B}&=\frac{1}{4\pi^{2}}\int_{0}^{\kh}\!dk\,\frac{k^{4}}{a^{4}}\sum_{\lambda=\pm}|\cA_{\lambda}|^{2}.
	\label{eq:rho-modes}
\end{align}
Since the scalar fields are homogeneous, Eqs.~\eqref{eq:AD-system} are linear even in the presence of backreaction. Therefore, the energy densities \eqref{eq:rho-modes} computed on the GEF background must reproduce the GEF values \eqref{eq:rhoEB-GEF}. This provides a nontrivial self-consistency test of the truncated chain; its results are presented in Sect.~\ref{sec:benchmarks}.

\section{Numerical results}\label{sec:numerics}

In this section, we present the numerical results. In intermediate formulas, we set $\Mpl=1$ and restore it in the final results.

\subsection{Background evolution and the choice of the energy scale}\label{sec:background}

\begin{figure}[t]
	\centering
	\includegraphics[width=\columnwidth]{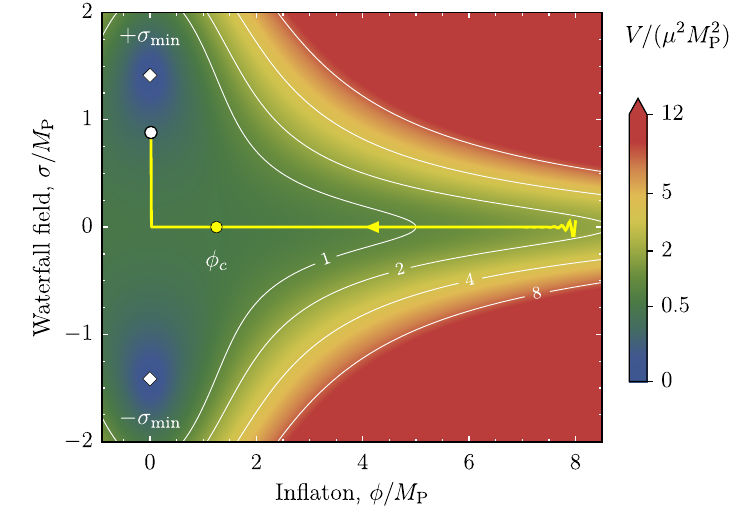}
	\caption{Potential \eqref{eq:V} in units of $\mu^{2}\Mpl^{2}$ for parameters \eqref{eq:shape} and the background trajectory without the gauge field (yellow solid line), which starts at $\phi_0=8\,\Mpl$, $\sigma_0=0.05\,\Mpl$ and is shown until the end of inflation (open circle). The filled circle marks the critical point $\phi_c=M/g$, and the diamonds mark the minima $\sigma=\pm\sigma_{\min}$. The white lines are the level lines of the potential. The color scale is nonlinear and saturates at $V=12\,\mu^{2}\Mpl^{2}$.}
	\label{fig:potential}
\end{figure}

Let us start with the background evolution without the gauge field. Potential \eqref{eq:V} has a scaling property that allows one to separate its shape from the overall energy scale. Indeed, introducing the parametrization
\begin{equation}
	\label{eq:scaling}
	M=\mu,\quad m=\hat m\,\mu,\quad g=\hat g\,\frac{\mu}{\Mpl},\quad \lambda=\hat\lambda\,\frac{\mu^{2}}{\Mpl^{2}},
\end{equation}
where $\hat m$, $\hat g$, and $\hat\lambda$ are dimensionless numbers, we get $V=\mu^{2}\Mpl^{2}\,\hat v(\phi/\Mpl,\sigma/\Mpl)$, and the function $\hat v$ does not depend on $\mu$. Consequently, in the absence of the gauge field, the trajectory $\{\phi(N),\sigma(N)\}$ is the same for all $\mu$, while $H\propto\mu$, and the cosmic time enters only through the combination $\mu t$. The coupling function \eqref{eq:f} depends on $\phi/\Mpl$ and $\sigma^{2}-M^{2}/\lambda=\sigma^{2}-\sigma_{\min}^{2}$; therefore, it is not affected by the rescaling. The shape parameters are chosen as follows:
\begin{equation}
	\label{eq:shape}
	\hat\lambda=0.5,\qquad \hat g=0.8,\qquad \hat m=0.2,
\end{equation}
for which $\phi_c=1.25\,\Mpl$, $\sigma_{\min}=\sqrt2\,\Mpl$, and the energy density at the bottom of the valley at $\phi\to0$ equals $V_0=M^{4}/(4\lambda)=\mu^{2}\Mpl^{2}/2$. The potential and the inflationary trajectory (yellow solid line) are shown in Fig.~\ref{fig:potential}.

The gauge field removes the degeneracy with respect to $\mu$. As long as backreaction is negligible, the electromagnetic energy density is proportional to $H^{4}$, whereas the total energy density equals $\rho=3\Mpl^{2}H^{2}$. Therefore,
\begin{equation}
	\label{eq:mu-scaling}
	\frac{\rhoEM}{\rho}\propto\frac{H^{2}}{\Mpl^{2}}\propto\frac{\mu^{2}}{\Mpl^{2}}\qquad\text{at fixed } c_1,\ c_2,
\end{equation}
so that $\mu$ controls the importance of backreaction. For definiteness, in what follows, we take
\begin{equation}
	\label{eq:mu-value}
	\mu=10^{-5}\,\Mpl ,
\end{equation}
which corresponds to $H\simeq(3.1$--$8.6)\times10^{-6}\,\Mpl$ during inflation.

\begin{figure}[t]
	\centering
	\includegraphics[width=\columnwidth]{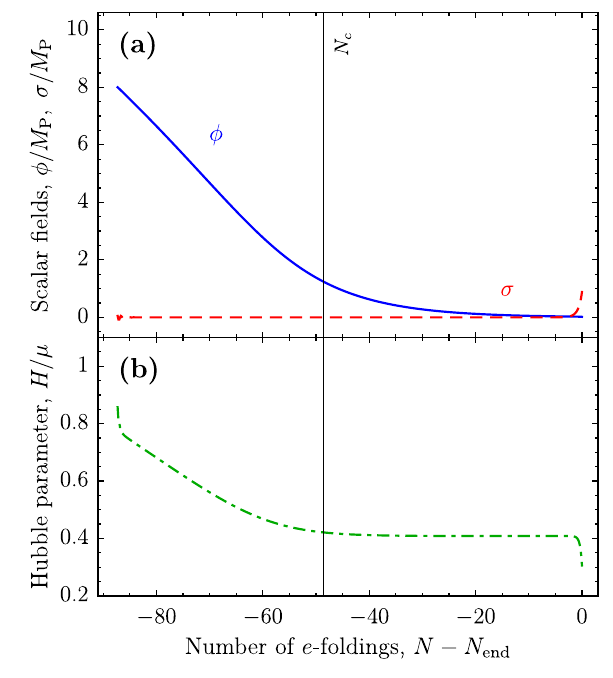}
	\caption{Background evolution without the gauge field as a function of the number of $e$-foldings counted from the end of inflation, $N-N_{\mathrm{end}}$: (a) the inflaton (blue solid line) and the waterfall field (red dashed line); (b) the Hubble parameter in units of $\mu$ (green dash-dotted line). The vertical line marks the critical point, $N_c-N_{\mathrm{end}}=-48.7$ ($N_c=38.6$, $N_{\mathrm{end}}=87.3$). In terms of $N$, the curves do not depend on $\mu$.}
	\label{fig:background}
\end{figure}

The evolution starts from the initial conditions
\begin{alignat}{2}
	\phi_0&=8\,\Mpl,&\qquad \sigma_0&=0.05\,\Mpl,\nonumber\\
	\dot\phi_0&=-\frac{V_{,\phi}}{\sqrt{3V}}\,\Mpl,&\qquad \dot\sigma_0&=-\frac{V_{,\sigma}}{\sqrt{3V}}\,\Mpl ,
	\label{eq:ini}
\end{alignat}
where the potential and its derivatives are evaluated at $(\phi_0,\sigma_0)$. At this moment, the gauge field is assumed to be in the vacuum state; in other words, the coupling to the gauge field is switched on at $\phi=\phi_0$. The background solution without the gauge field is shown in Fig.~\ref{fig:background}: panel~(a) shows the inflaton (blue solid line) and the waterfall field (red dashed line), and panel~(b) shows the Hubble parameter (green dash-dotted line). Three stages can be distinguished.

During the first stage, the inflaton slowly rolls along the valley from $\phi_0$ to the critical value $\phi_c$, which is reached at $N_c=38.6$. Since the waterfall field is heavy in the valley, $m_\sigma^{2}=g^{2}\phi^{2}-M^{2}\gg H^{2}$, its initial displacement $\sigma_0$ does not relax monotonically. Instead, $\sigma$ oscillates with the frequency $m_\sigma$, which initially equals $(g^{2}\phi_0^{2}-M^{2})^{1/2}=6.3\,\mu$, and the expansion damps these oscillations approximately as $a^{-3/2}$. By the time the critical point is reached, their amplitude decreases to $\sim10^{-26}\,\Mpl$.

During the second stage, i.e., for $\phi<\phi_c$, the field $\sigma$ is tachyonic and grows exponentially. Its growth rate can be found as follows. As long as $|\sigma|\ll\sigma_{\min}$, Eq.~\eqref{eq:KG-sigma} without the gauge field can be linearized,
\begin{equation}
	\label{eq:sigma-lin}
	\ddot\sigma+3H\dot\sigma+\big(g^{2}\phi^{2}-M^{2}\big)\,\sigma=0 .
\end{equation}
For $\phi\ll\phi_c$, the term $g^{2}\phi^{2}$ is negligible compared to $M^{2}$, and the Hubble parameter is almost constant, $H^{2}\simeq V_0/(3\Mpl^{2})=\mu^{2}/6$. Using the number of $e$-foldings as the time variable, we get $\sigma''+3\sigma'-(M^{2}/H^{2})\,\sigma=0$, where the prime denotes the derivative with respect to $N$. Its growing solution is $\sigma\propto e^{sN}$, where $s$ is the positive root of the characteristic equation $s^{2}+3s-M^{2}/H^{2}=0$, i.e.,
\begin{equation}
	\label{eq:s-rate}
	s=-\frac32+\Big(\frac94+\frac{M^{2}}{H^{2}}\Big)^{1/2}\simeq1.37
\end{equation}
since $M^{2}/H^{2}=6$. In the numerical solution, the rate $d\ln|\sigma|/dN$ approaches this value for $\phi\ll\phi_c$. Since the seed is extremely small, this growth takes $48.7$ $e$-foldings, during which the Universe keeps inflating with an almost constant Hubble parameter.

Finally, when $\sigma$ becomes comparable to $\sigma_{\min}$, the potential energy is rapidly converted into the kinetic energy of the waterfall field. The parameter $\epsilon_H$ reaches unity at $N_{\mathrm{end}}=87.3$ ($\mu t_{\mathrm{end}}=190.6$), when $\phi=0.018\,\Mpl$ and $\sigma=0.88\,\Mpl$. After that, both fields oscillate around the minimum of the potential.

There are two features of this background we would like to comment on. First, the classical value of the waterfall field at the critical point is many orders of magnitude smaller than the amplitude of its quantum fluctuations, $H/2\pi\simeq0.07\,\mu$. In a complete treatment, the waterfall is seeded by these fluctuations \cite{Martin:2011ib,Clesse:2015wea,Kawasaki:2015ppx}. Nevertheless, we keep the classical description, which defines a closed deterministic system suitable for studying backreaction, and return to this issue in Sects.~\ref{sec:duration} and \ref{sec:conclusions}. Second, the mass term dominates the slope of the valley. Indeed, at $\phi\simeq2\,\Mpl$, which is reached approximately $55$ $e$-foldings before the end of inflation, $\eta_V=\Mpl^{2}V_{,\phi\phi}/V\simeq0.07$ and $\epsilon_V\simeq0.01$; therefore, the single-field slow-roll estimate gives a blue-tilted spectrum of curvature perturbations, $n_s-1\simeq2\eta_V-6\epsilon_V\simeq+0.08$, and the tensor-to-scalar ratio $r\simeq16\epsilon_V\simeq0.15$. Thus, the model with these parameters does not describe the observed perturbations realistically; here, it serves as a test bed for the gauge-field dynamics on a two-field background.

\subsection{Region of the parameter space free of strong coupling}\label{sec:SCregion}

\begin{figure}[t]
	\centering
	\includegraphics[width=\columnwidth]{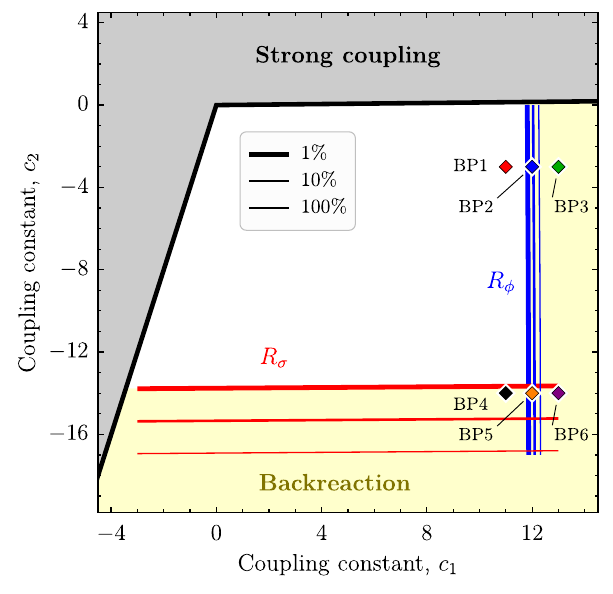}
	\caption{Plane of the coupling constants $(c_1,c_2)$. In the gray region bounded by the thick black line [Eq.~\eqref{eq:SC-wedge}], the condition $f\ge1$ is violated during inflation. In the light-yellow region, at least one of the backreaction ratios \eqref{eq:Rratio}, estimated in the test-field approximation, exceeds $1\%$. The contours of $R_\phi$ (blue solid lines) and $R_\sigma$ (red solid lines) at the levels $1\%$, $10\%$, and $100\%$ are shown in the scanned range $-3\le c_1\le13$, $-17\le c_2\le0$; the thicker the line, the lower the level. The diamonds show the benchmark points of Table~\ref{tab:BP} in the colors of Figs.~\ref{fig:benchmarks}--\ref{fig:endinfl}.}
	\label{fig:plane}
\end{figure}

Let us now determine the region of the parameter space that is free of strong coupling. For the coupling function \eqref{eq:f}, we have
\begin{equation}
	\label{eq:lnf}
	\ln f=c_1\phi+c_2\,(\sigma^{2}-\sigma_{\min}^{2}) .
\end{equation}
During inflation, $\phi>0$ and $\sigma^{2}<\sigma_{\min}^{2}$; therefore, condition \eqref{eq:SC} is equivalent to
\begin{align}
	&c_2\le c_1\,r(t)\quad\text{for all } t\le t_{\mathrm{end}},\nonumber\\
	&r(t)\equiv\frac{\phi(t)}{\sigma_{\min}^{2}-\sigma^{2}(t)}>0 .
	\label{eq:SC-r}
\end{align}
On the background solution shown in Fig.~\ref{fig:background}, the function $r$ decreases from $r_{\max}=\phi_0/(\sigma_{\min}^{2}-\sigma_0^{2})=4.0$ at the beginning to $r_{\min}=0.013$ shortly before the end of inflation. Thus, the region free of strong coupling is the wedge
\begin{alignat}{2}
	c_2&\le r_{\min}\,c_1&\quad&\text{for } c_1\ge0,\nonumber\\
	c_2&\le r_{\max}\,c_1&\quad&\text{for } c_1<0 ,
	\label{eq:SC-wedge}
\end{alignat}
shown in Fig.~\ref{fig:plane}. The physical meaning of this constraint is clear: $f$ must decrease toward unity, which requires $c_1>0$ for the factor that depends on the decreasing field $\phi$ and $c_2<0$ for the factor that depends on the growing $\sigma^{2}$. The ``wrong'' sign of one constant can be compensated by the other one only at the cost of a large hierarchy. Note that $r_{\max}$ depends on the initial value $\phi_0$, i.e., on the total duration of inflation, whereas $r_{\min}$ is determined only by the end of inflation. Consequently, the part of the wedge with $c_1<0$ is free of strong coupling only formally: since $r_{\max}\propto\phi_0$, this part narrows as the initial value of the inflaton increases, and any given point in it falls into the strong-coupling region for a sufficiently large $\phi_0$; for this reason, we do not consider benchmark points with $c_1<0$. Since the background expressed in terms of $N$ does not depend on $\mu$, region \eqref{eq:SC-wedge} is the same for all values of the energy scale.

We would like to emphasize that we impose condition \eqref{eq:SC} only during inflation. After inflation, the evolution of $\phi$ and $\sigma$ and, consequently, of $f$ depends on reheating: the oscillations of the fields may be strongly damped because of intensive particle production, and their dynamics cannot be followed without a model of reheating. Therefore, all constraints on the coupling constants in this paper are derived from the field dynamics during inflation.

For $c_1>0$ and $c_2\leq 0$, the coupling function decreases in time. It is convenient to characterize the rate of this decrease by the local power-law index
\begin{equation}
	\label{eq:n-def}
	n\equiv-\frac{d\ln f}{dN}=c_1\Big|\frac{d\phi}{dN}\Big|-c_2\,\frac{d\sigma^{2}}{dN} .
\end{equation}
For $f\propto a^{-n}$ with constant $n$, one has $\varsigma=n(n-1)$, and the spectra of superhorizon modes behave as $d\rho_E/d\ln k\propto H^{4}(k/aH)^{4-2n}$ and $d\rho_B/d\ln k\propto H^{4}(k/aH)^{6-2n}$ \cite{Martin:2007ue,Demozzi:2009fu}. For $n<2$, both spectra are blue-tilted, and the energy densities remain of order $H^{4}$. For $n>2$, the electric spectrum is red-tilted, and $\rho_E$ grows as $a^{2n-4}$; this is the origin of the backreaction problem in kinetic coupling models with a decreasing coupling function. The two terms in Eq.~\eqref{eq:n-def} are important at different stages.

First, in the valley, $\sigma\approx0$ and $n=c_1|d\phi/dN|$. In the slow-roll approximation, $|d\phi/dN|=\Mpl^{2}V_{,\phi}/V=m^{2}\phi/(V_0+m^{2}\phi^{2}/2)$, which takes the maximal value $m\Mpl/\sqrt{2V_0}=0.2$ at $\phi=\sqrt{2V_0}/m=5\,\Mpl$. Thus, in the valley, $n\le0.2\,c_1$, and the electric field is efficiently generated there only for $c_1>10$.

Second, at the waterfall, $\sigma^{2}\propto e^{2sN}$, and the second term in Eq.~\eqref{eq:n-def} equals $2s|c_2|\sigma^{2}\simeq2.7\,|c_2|\,\sigma^{2}/\Mpl^{2}$. It is negligible during almost the whole waterfall stage and exceeds two only at its very end, when $\sigma^{2}\gtrsim0.7\,\Mpl^{2}/|c_2|$. This leads to a short burst of gauge-field production at the end of inflation.

These estimates suggest that, inside the region free of strong coupling, the parameter $c_1$ controls gauge-field production in the valley, while $c_2$ controls the burst at the end of the waterfall, and the two channels are almost independent of each other. For this reason, we choose six benchmark points (BP) that form a grid in the plane of the coupling constants (see Fig.~\ref{fig:plane} and Table~\ref{tab:BP}). Namely, the values $c_1=11$, $12$, and $13$ are combined with $c_2=-3$ (BP1, BP2, and BP3) and with $c_2=-14$ (BP4, BP5, and BP6). Although the values of $c_1$ are close to each other, the electric energy density produced in the valley depends on $c_1$ exponentially, and these three values correspond to the regimes without backreaction, at its onset, and with strong backreaction, respectively. The two rows of the grid differ in the strength of the waterfall channel.

In order to see how quickly backreaction sets in when the coupling constants are varied, we use a simple estimate. First, we solve the GEF equations for the gauge field on the fixed background without the gauge field (the test-field approximation) on a grid of points in the part of the region $-3\le c_1\le13$, $-17\le c_2\le0$ that is free of strong coupling (see Appendix~\ref{app:numerics} for details). Then, we compare the backreaction terms on the right-hand sides of Eqs.~\eqref{eq:KG-phi} and \eqref{eq:KG-sigma} with the larger of the two other terms that govern the motion of the corresponding field, i.e., the Hubble friction and the potential gradient:
\begin{align}
	R_\phi&=\frac{|c_1(\cE^{(0)}-\cB^{(0)})|/\Mpl}{\max\big(3H|\dot\phi|,\,|V_{,\phi}|\big)},\nonumber\\
	R_\sigma&=\frac{|2c_2\sigma(\cE^{(0)}-\cB^{(0)})|/\Mpl^{2}}{\max\big(3H|\dot\sigma|,\,|V_{,\sigma}|\big)} .
	\label{eq:Rratio}
\end{align}
The friction term is needed because $V_{,\sigma}$ vanishes at the critical point. The maximum of $R_\phi$ is taken over the interval $N_{\mathrm{end}}-80\le N\le N_{\mathrm{end}}-3$, where the inflaton drives the evolution, and the maximum of $R_\sigma$ is taken over the last five $e$-foldings of inflation. Figure~\ref{fig:plane} shows the region where at least one of these maxima exceeds $1\%$ (light-yellow shading) and the contours of $R_\phi$ (blue solid lines) and $R_\sigma$ (red solid lines) at the levels $1\%$, $10\%$, and $100\%$.

We would like to emphasize that this is only a naive estimate rather than a self-consistent solution. Since the gauge field is not allowed to act on the background, the ratios are not bounded and grow without limit as the absolute values of the coupling constants increase. For example, for BP3 and BP6, the estimate gives $R_\phi\sim10^{3}$, whereas in the self-consistent solutions discussed in Sect.~\ref{sec:benchmarks}, $R_\phi$ does not exceed $0.23$. Therefore, only the $1\%$ contours, which bound the region where the gauge field can be treated as a test field, have a direct meaning. The contours at $10\%$ and especially at $100\%$ are rather conventional and merely show how fast backreaction grows.

As one can see in Fig.~\ref{fig:plane}, backreaction grows very fast. For the inflaton, $R_\phi$ reaches its maximum in the valley, and its three contours are almost vertical and lie in the narrow band $11.8\lesssim c_1\lesssim12.3$. For the waterfall field, $R_\sigma$ reaches its maximum at the end of inflation, and its contours are almost horizontal and lie between $c_2\approx-14$ and $-17$. Thus, the two families of contours are almost orthogonal, in agreement with the estimates given above. As for the benchmark points, BP1 lies in the test-field region, BP2 and BP5 lie inside the band of the $R_\phi$ contours, and BP3 and BP6 lie to the right of it, while the points with $c_2=-14$ are located between the $1\%$ and $10\%$ contours of $R_\sigma$.

The two channels affect the duration of inflation differently. In the valley, the gauge field slows down the inflaton and delays the critical point (see Table~\ref{tab:BP}); however, the total duration of inflation may change in either direction (see Sect.~\ref{sec:duration}). For $c_2<0$ and a dominant electric field, the force acting on the waterfall field is directed against the growth of $\sigma$. However, it acts only at the very end of inflation and, for the points with $c_2=-14$, does not change its duration noticeably (see Sect.~\ref{sec:benchmarks}).

\subsection{Gauge-field production at the benchmark points}\label{sec:benchmarks}

\begin{figure*}[t]
	\centering
	\includegraphics[width=\textwidth]{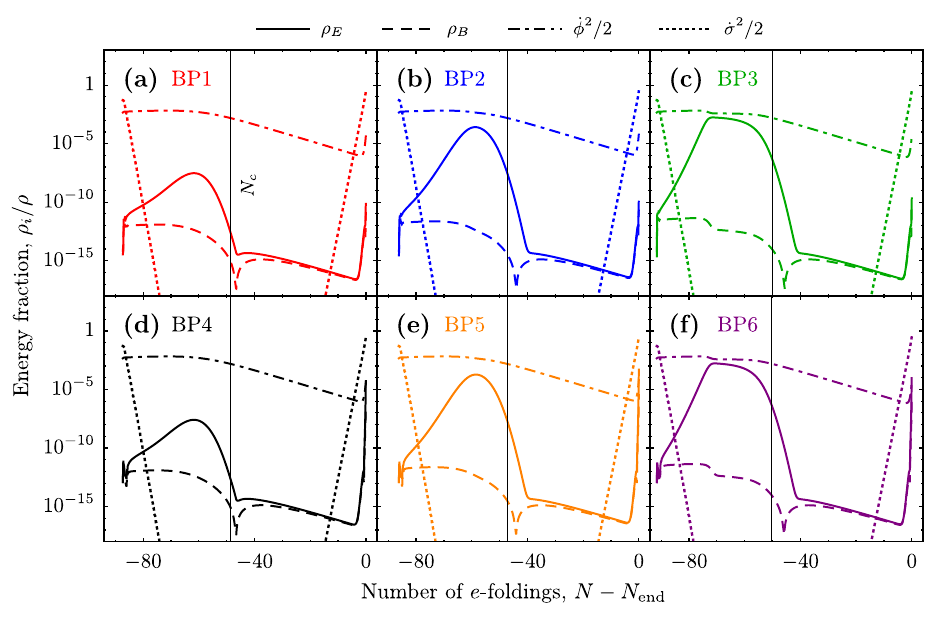}
	\caption{Time dependence of the electric energy density (solid lines), the magnetic energy density (dashed lines), and the kinetic energy densities of the inflaton, $\dot\phi^{2}/2$ (dash-dotted lines), and the waterfall field, $\dot\sigma^{2}/2$ (dotted lines), in units of the total energy density for the benchmark points BP1--BP6 [panels (a)--(f)], obtained from the GEF with backreaction. The upper and lower rows correspond to $c_2=-3$ and $c_2=-14$, and the columns correspond to $c_1=11$, $12$, and $13$ (see Table~\ref{tab:BP}). In the valley, where $\sigma$ oscillates, its kinetic energy is averaged over the oscillations. The number of $e$-foldings is counted from the end of inflation in each solution; the thin vertical lines mark the critical point.}
	\label{fig:benchmarks}
\end{figure*}

\begin{figure*}[t]
	\centering
	\includegraphics[width=\textwidth]{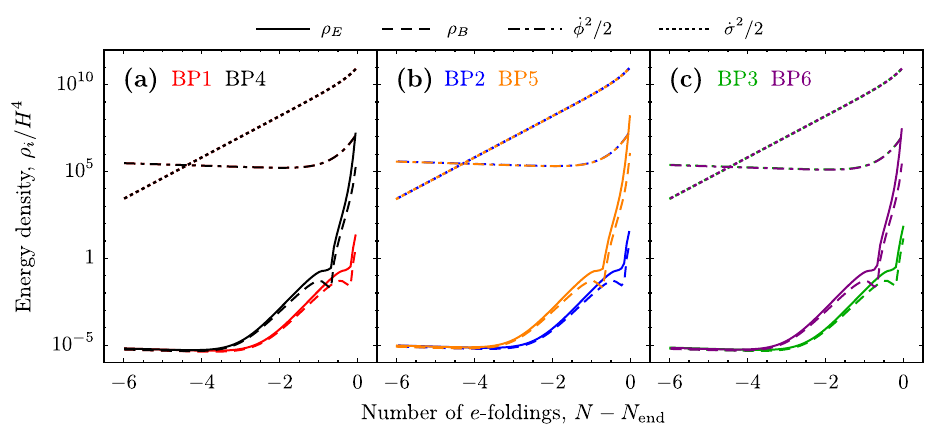}
	\caption{Burst of gauge-field production at the end of the waterfall: time dependence of the electric energy density (solid lines), the magnetic energy density (dashed lines), and the kinetic energy densities of the inflaton (dash-dotted lines) and the waterfall field (dotted lines) in units of $H^{4}$ during the last six $e$-foldings of inflation for (a) BP1 and BP4 ($c_1=11$), (b) BP2 and BP5 ($c_1=12$), and (c) BP3 and BP6 ($c_1=13$). The points with $c_2=-3$ and $c_2=-14$ are shown in different colors, which are indicated in the panels. The number of $e$-foldings is counted from the end of inflation in each solution.}
	\label{fig:waterfall}
\end{figure*}

Let us now consider the self-consistent solutions for the benchmark points. For every point, we solve the GEF system with backreaction for several truncation orders (see Appendix~\ref{app:numerics}); all quantities quoted below are obtained from the GEF with $n_{\max}=41$, and $\rho=3\Mpl^{2}H^{2}$ denotes the total energy density of the same solution. The time dependence of the electric (solid lines) and magnetic (dashed lines) energy densities together with the kinetic energy densities of the inflaton (dash-dotted lines) and the waterfall field (dotted lines) is shown in Figs.~\ref{fig:benchmarks} and \ref{fig:waterfall}, and the main characteristics of the solutions are listed in Table~\ref{tab:BP}.

\begin{table*}[t]
\caption{Benchmark points for $\mu=10^{-5}\,\Mpl$ and the main characteristics of the GEF solutions with backreaction. Here, $\max\rhoEM/\rho$ is the maximal energy fraction of the gauge field in the valley, which is reached at $N_{\max}$, $(\rhoEM/\rho)_{\mathrm{end}}$ is its value at the end of inflation (its accuracy is discussed at the end of Sect.~\ref{sec:benchmarks}), and $\Delta N_c$ and $\Delta N$ are the shifts of the critical point and the end of inflation with respect to the solution without the gauge field ($N_c=38.62$, $N_{\mathrm{end}}=87.30$).}
\label{tab:BP}
\begin{tabular*}{\textwidth}{@{\extracolsep\fill}lccccccc}
\toprule
 & $c_1$ & $c_2$ & $\max\rhoEM/\rho$ & $N_{\max}$ & $(\rhoEM/\rho)_{\mathrm{end}}$ & $\Delta N_c$ & $\Delta N$ \\
\midrule
BP1 & 11 & $-3$ & $3.0\times10^{-8}$ & 25.5 & $2.6\times10^{-10}$ & $<10^{-4}$ & $+0.001$ \\
BP2 & 12 & $-3$ & $2.6\times10^{-4}$ & 27.4 & $2.7\times10^{-10}$ & $0.26$ & $-1.16$ \\
BP3 & 13 & $-3$ & $1.7\times10^{-3}$ & 20.2 & $2.7\times10^{-10}$ & $2.94$ & $+4.28$ \\
BP4 & 11 & $-14$ & $2.6\times10^{-8}$ & 25.5 & $1.4\times10^{-3}$ & $<10^{-4}$ & $+0.002$ \\
BP5 & 12 & $-14$ & $1.9\times10^{-4}$ & 27.7 & $1.4\times10^{-3}$ & $0.19$ & $-1.11$ \\
BP6 & 13 & $-14$ & $1.7\times10^{-3}$ & 20.9 & $1.4\times10^{-3}$ & $2.72$ & $+4.27$ \\
\bottomrule
\end{tabular*}
\end{table*}

For all benchmark points, the evolution of the gauge field follows the same pattern (see Fig.~\ref{fig:benchmarks}). First, in the valley, the electric energy density grows as long as $n>2$, reaches its maximum at $N\simeq20$--$28$, i.e., $58$--$71$ $e$-foldings before the end of inflation, and then decreases, while the magnetic energy density remains at the vacuum level, $\rho_B/\rho\lesssim5\times10^{-12}$. Indeed, for $n>2$, the electric spectrum is red-tilted (see Sect.~\ref{sec:SCregion}), and $\rho_E$ is dominated by the modes that crossed the horizon at the beginning of the evolution, whereas the magnetic spectrum remains blue-tilted. As a result, gauge-field production in the valley depends on the moment $\phi_0$ at which the coupling is switched on, since this moment determines for how long the electric field has been growing. Second, during the waterfall stage, $n<2$, both spectra are blue-tilted, and the energy densities decrease to the level of the vacuum contribution of the modes with $k<\kh$, $\rho_{E,B}/\rho\sim10^{-17}$--$10^{-15}$. Finally, during the last $e$-folding, the second term in Eq.~\eqref{eq:n-def} becomes important, and the burst described in Sect.~\ref{sec:SCregion} occurs; its magnitude is determined by $c_2$ alone.

The kinetic energies of the scalar fields shown in Fig.~\ref{fig:benchmarks} complete this picture. In the valley, the kinetic energy of the inflaton remains at the level of a few times $10^{-3}$ of the total energy density. The kinetic energy of the waterfall field is significant only during the first $e$-foldings, when the initial displacement $\sigma_0$ oscillates and decays, and at the end of the waterfall stage, when it grows up to one third of the total energy density at the end of inflation. For all benchmark points, $\ln f$ remains positive during inflation, with the minimal values $3.87$--$3.92$ for $c_2=-3$ and $17.3$--$17.4$ for $c_2=-14$; therefore, the gauge coupling remains weak.

The point BP1 ($c_1=11$) illustrates the test-field regime. The electric energy density grows in the valley up to $\rhoEM/\rho=3.0\times10^{-8}$ at $N\simeq25.5$ and remains negligible. Backreaction plays no role in this case: the critical point is shifted by less than $10^{-4}$ $e$-foldings, and the duration of inflation changes only by $\Delta N=0.001$.

For BP2 ($c_1=12$), backreaction sets in. The electric energy density reaches $\rhoEM/\rho=2.6\times10^{-4}$ at $N\simeq27$, the friction force in Eq.~\eqref{eq:KG-phi} slows down the inflaton, and the critical point is reached $0.26$ $e$-foldings later. Nevertheless, inflation ends $1.16$ $e$-foldings \emph{earlier} than without the gauge field. We analyze this effect in Sect.~\ref{sec:duration}.

For BP3 ($c_1=13$), backreaction is strong. The electric energy density stops growing at $N\simeq20$ and then slowly decreases from $\rho_E/\rho=1.7\times10^{-3}$ at $N=20$ to $8.3\times10^{-4}$ at $N=30$. In the valley, the waterfall field is negligible, and the model behaves in the same way as single-field inflation with the kinetic coupling \cite{Sobol:2018djj,Lysenko:2025pse}: the gauge field acts on the inflaton as additional friction [see Eq.~\eqref{eq:KG-phi}] and slows it down. Indeed, at $N=25$, the fraction $\dot\phi^{2}/2\rho$ equals $3.8\times10^{-3}$ for BP3 and $5.6\times10^{-3}$ for BP1 [see Figs.~\ref{fig:benchmarks}(a) and \ref{fig:benchmarks}(c)]. Therefore, backreaction prolongs the stage in the valley: the critical point is reached $2.9$ $e$-foldings later. In this case, inflation as a whole becomes $4.3$ $e$-foldings longer.

Let us now turn to the points with $c_2=-14$, which probe the waterfall channel. For BP4, BP5, and BP6, the evolution in the valley is close to that for BP1, BP2, and BP3, respectively. The differences in Table~\ref{tab:BP}, which reach $27\%$ for BP5 at the onset of backreaction, arise during the first $e$-foldings, when the decaying oscillations of $\sigma$ still contribute to the index through the second term in Eq.~\eqref{eq:n-def}. However, during the last $e$-folding of inflation, the energy density of the gauge field grows by about nine orders of magnitude and reaches $\rhoEM/\rho\simeq1.4\times10^{-3}$ at the end of inflation, whereas for $c_2=-3$, it grows by about three orders of magnitude and reaches only $\rhoEM/\rho\simeq3\times10^{-10}$ (see Fig.~\ref{fig:waterfall}). The electric field dominates, however, its energy density remains more than two orders of magnitude smaller than the kinetic energy of the waterfall field. The burst develops too late to affect the duration of inflation. Indeed, the latter changes by $0.002$ $e$-foldings for BP4, while for BP5 and BP6, it is determined by the valley: $\Delta N=-1.11$ and $4.27$ compared to $-1.16$ and $4.28$ for BP2 and BP3, respectively. Within the accuracy of our calculation, the magnitude of the burst is the same for BP4--BP6, which confirms that the two channels are independent.

We would like to emphasize that the benchmark points illustrate the regimes possible in this model rather than a realistic scenario. The CMB scales left the horizon $50$--$60$ $e$-foldings before the end of inflation. For BP2, BP3, BP5, and BP6, the electric field is still strong at that time, with $\rho_E/\rho$ up to $(1.9$--$6.1)\times10^{-4}$. Such a field sources additional curvature perturbations and non-Gaussianity, which are tightly constrained by the CMB data \cite{Barnaby:2012tk,Fujita:2014sna,Ferreira:2014hma}. Moreover, as we discussed in Sect.~\ref{sec:background}, the potential with parameters \eqref{eq:shape} does not reproduce the observed spectrum of curvature perturbations by itself.

Finally, let us discuss the accuracy of these results. For this purpose, we compare the results of the truncated GEF with the mode-by-mode solution (see Sect.~\ref{sec:MbM}) computed on the background of the GEF solution with backreaction or, for BP1, where backreaction is negligible, on the background without the gauge field. This test is meaningful only where the spectra are blue-tilted, i.e., for the magnetic energy density in the valley and for both energy densities during the waterfall stage, after the modes amplified in the valley have decayed. For the red-tilted electric spectrum in the valley, the set of computed modes is incomplete (see Appendix~\ref{app:numerics}). In these domains, the median deviation between the two methods is about $1\%$ for $\rho_B$ in the valley and about $0.5\%$ for $\rho_E$ and $\rho_B$ during the waterfall stage. However, the agreement becomes worse when the coupling function changes rapidly. During the last three $e$-foldings of inflation, the GEF values of $\rho_E$ exceed the mode-by-mode ones by up to $15\%$ for $c_2=-3$ and up to $40\%$ for $c_2=-14$. At the end of inflation, they exceed them by a factor of $1.4$--$1.5$ for the points where the two results can be compared at that moment (BP2, BP4, and BP6). Since the results do not depend on the truncation order (see Appendix~\ref{app:numerics}), this difference is not a truncation effect. It characterizes the accuracy of the description of the modes crossing the horizon, which assumes a slowly varying $\varsigma$ (see Appendix~\ref{app:boundary}). Therefore, the values of $(\rhoEM/\rho)_{\mathrm{end}}$ in Table~\ref{tab:BP} are accurate only within a factor of about $1.5$. All values quoted in this paper are obtained from the GEF.

\subsection{Backreaction and the duration of inflation}\label{sec:duration}

In single-field models, the backreaction of the produced gauge field acts on the inflaton as additional friction and, therefore, prolongs inflation. This is true for both the kinetic \cite{Sobol:2018djj,Lysenko:2025pse} and axial \cite{Anber:2009ua,Notari:2016npn,Figueroa:2023oxc} couplings. Naively, one would expect the same behavior in hybrid inflation. However, Table~\ref{tab:BP} shows that this is not the case: for BP3 and BP6, inflation becomes longer by $4.3$ $e$-foldings, whereas for BP2 and BP5, it becomes shorter by $1.16$ and $1.11$ $e$-foldings, respectively, although for all four points, the critical point is reached later than without the gauge field. Note that the results for $c_2=-3$ and $c_2=-14$ are close to each other, although the force acting on the waterfall field [see Eq.~\eqref{eq:BRforce}] is proportional to $c_2$. Therefore, the shortening of inflation is not caused by the direct action of the gauge field on $\sigma$.

\begin{figure}[t]
	\centering
	\includegraphics[width=\columnwidth]{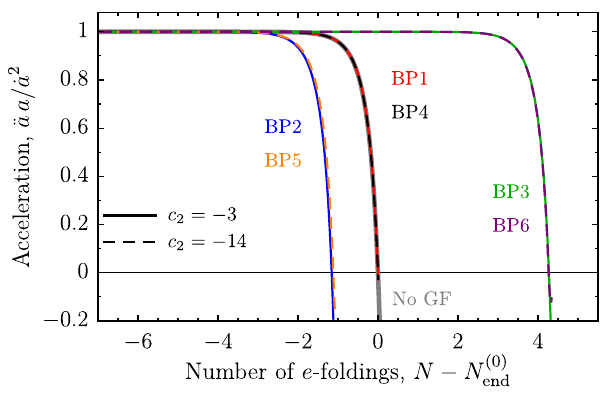}
	\caption{Quantity $\ddot a a/\dot a^{2}=1-\epsilon_H$ near the end of inflation for the benchmark points with $c_2=-3$ (solid lines) and $c_2=-14$ (dashed lines) and for the solution without the gauge field (thick gray solid line labeled ``No~GF'') as a function of the number of $e$-foldings counted from the end of inflation in the latter, $N-N_{\mathrm{end}}^{(0)}$. Inflation ends where the curves cross zero (thin horizontal line). The curves for BP1 and BP4 practically coincide with the thick gray line, the curves for BP3 and BP6 coincide with each other, and those for BP2 and BP5 differ by $0.04$ $e$-foldings. The curve for BP5 ends at the first exported point after the end of inflation; shortly after that, the energy density of the gauge field becomes comparable to the total one.}
	\label{fig:endinfl}
\end{figure}

In order to understand this behavior, we represent the total number of $e$-foldings as the sum of the durations of the two stages, $N_{\mathrm{end}}=N_c+N_{\mathrm{wf}}$. In the region free of strong coupling, force \eqref{eq:BRforce} acting in the valley is directed against the velocity of the inflaton; therefore, the first stage can only become longer, $\Delta N_c\ge0$. During the second stage, the waterfall field grows as $e^{sN}$ [see Eq.~\eqref{eq:s-rate}] until it becomes comparable to $\sigma_{\min}$. This means that $N_{\mathrm{wf}}=\mathrm{const}-s^{-1}\ln A$, where $A$ is the amplitude of the growing mode, and
\begin{equation}
	\label{eq:dN-decomp}
	\Delta N=\Delta N_c-\frac{1}{s}\ln\frac{A}{A_0} ,
\end{equation}
where the subscript $0$ refers to the solution without the gauge field. Our solutions satisfy this relation. Indeed, at a fixed number of $e$-foldings after the critical point, the waterfall field is larger than without the gauge field by a factor of $7$ for BP2 and $6$ for BP5 and smaller by a factor of $6$ for BP3 and $8$ for BP6, in agreement with the values of $\Delta N_c-\Delta N$ that follow from Table~\ref{tab:BP}. Thus, the duration of inflation changes because of two competing effects: the delay of the critical point and the change in the amplitude with which the waterfall field enters the tachyonic stage.

This amplitude is inherited from the valley. There, $\sigma$ is small and satisfies the linear equation \eqref{eq:sigma-lin}, in which the gauge field only shifts $m_\sigma^{2}$ [see Eq.~\eqref{eq:KG-sigma}]. As long as $m_\sigma^{2}=g^{2}\phi^{2}-M^{2}\gg H^{2}$, its solution in the Wentzel-Kramers-Brillouin (WKB) approximation reads
\begin{equation}
	\label{eq:WKB}
	\sigma\simeq\frac{C}{a^{3/2}m_\sigma^{1/2}}\cos\Theta,\quad \Theta(t)=\vartheta+\int_{0}^{t}m_\sigma\,dt' ,
\end{equation}
where the constants $C$ and $\vartheta$ are fixed by the initial conditions. Near $\phi_c$, where $m_\sigma\to0$, this approximation fails; therefore, the amplitude of the growing mode cannot be found by taking Eq.~\eqref{eq:WKB} at the critical point. However, since the equation is linear, $A$ is the absolute value of a linear combination of the field and its velocity at any earlier moment $t_*$, i.e., of $\sigma_*\equiv\sigma(t_*)$ and $\dot\sigma_*\equiv\dot\sigma(t_*)$. We choose $t_*$ a fixed number of $e$-foldings before the critical point, where solution \eqref{eq:WKB} is still valid. Then, $\sigma_*$ and $\dot\sigma_*$ are linear combinations of $\cos\Theta(t_*)$ and $\sin\Theta(t_*)$ with the common factor $Ca^{-3/2}(t_*)\propto Ca_c^{-3/2}$, while $\Theta(t_*)$ differs by a constant from the phase at the critical point, $\Theta_c$. As a result, we obtain
\begin{equation}
	\label{eq:A-grow}
	A=\big|\alpha\,\sigma_*+\beta\,\dot\sigma_*\big|\propto C\,a_c^{-3/2}\,\big|\cos(\Theta_c+\delta)\big| ,
\end{equation}
where $a_c$ is the scale factor at the critical point. The coefficients $\alpha$ and $\beta$, the proportionality factor, and the constant phase shift $\delta$ are determined by the evolution of the background in the vicinity of the critical point. Thus, the amplitude of the growing mode is proportional to the amplitude of the oscillations extrapolated to the critical point and depends harmonically on their phase.

The delay of the critical point changes $A$ in two ways. First, the oscillations are damped for a longer time, which reduces $A$ by the factor $e^{-3\Delta N_c/2}$ and makes the waterfall longer. Second, the friction changes $\phi(t)$ and, consequently, $m_\sigma(t)$ and the phase accumulated before the critical point. Since $m_\sigma$ is several times larger than $H$ in the valley, even a delay by a fraction of an $e$-folding shifts the phase by an amount of order unity. This effect has no definite sign. In our solutions, the amplitudes for all four points are larger by a factor of $7$--$13$ than the damping factor alone would give. In terms of Eq.~\eqref{eq:A-grow}, this means that the solution without the gauge field lies close to a zero of $\cos(\Theta_c+\delta)$, where the growing mode is not excited, so that any phase shift increases $A$. For BP2 and BP5, this increase outweighs the delay of the critical point, and inflation becomes shorter. For BP3 and BP6, where the delay is an order of magnitude larger, inflation becomes longer. Figure~\ref{fig:endinfl} shows the end of inflation, i.e., the moment $\ddot a=0$, for all benchmark points.

Thus, we conclude that the shortening of inflation in the backreaction regime is not caused by any unusual action of the gauge field on the scalar fields: in the valley, the gauge field always slows down the inflaton, exactly as in single-field models. It is a consequence of the two-stage structure of hybrid inflation, in which a small perturbation of the first stage is transferred to the second one through the state of the waterfall field at the critical point. Note that this conclusion relies on the classical evolution of $\sigma$ through the critical point. As we mentioned in Sect.~\ref{sec:background}, for the parameters considered, the classical remnant of the oscillations is much smaller than the quantum fluctuations of the waterfall field, which then provide the seed for the instability \cite{Martin:2011ib,Clesse:2015wea,Kawasaki:2015ppx}. In such a case, the amplitude of the growing mode is not determined by the classical oscillations, and we expect the effect described here to be significantly modified or even absent. It is still relevant for the realizations in which the classical displacement of the waterfall field at the critical point exceeds its quantum fluctuations.

\section{Conclusion}\label{sec:conclusions}

In this work, we studied the production of an Abelian gauge field in the simplest model of hybrid inflation, in which this field is kinetically coupled to both the inflaton and the waterfall field through function \eqref{eq:f}. In order to describe the coupled evolution of the two scalar fields, the scale factor, and the gauge field, we generalized the GEF to the case of two scalar fields and checked it against the mode-by-mode solution on the same background in the cases where the spectra of the gauge field are blue-tilted. Our main findings are the following.

First, we showed that the condition $f\ge1$ restricts the coupling constants to wedge \eqref{eq:SC-wedge}, which is determined by the extremal values of the ratio $\phi/(\sigma_{\min}^{2}-\sigma^{2})$ along the trajectory.

Second, we found that, inside this region, the gauge field is produced through two practically independent channels. The first one is the slow amplification in the valley, which is controlled by $c_1$ and is efficient only for $c_1>10$. The second one is the short burst at the end of the waterfall, which is controlled by $c_2$ and generates fields on scales of the order of the horizon at the end of inflation with an energy density that grows exponentially with $|c_2|$. A simple test-field estimate showed that, in both channels, backreaction sets in abruptly: its ratio to the other forces acting on the corresponding field grows from $1\%$ to $100\%$ between $c_1\simeq11.8$ and $12.3$ for the inflaton and between $c_2\approx-14$ and $-17$ for the waterfall field. Since $f$ decreases, both channels produce mainly electric fields; in the valley, the magnetic energy density remains at the vacuum level.
Therefore, if the gauge field is identified with the photon, the model in its present form does not generate large-scale magnetic fields; for other Abelian fields, such as a dark photon, this means that the field is produced mainly in its electric component.

Third, we showed that, in the valley, the model behaves in the same way as single-field inflation with the kinetic coupling: backreaction slows down the inflaton, so that the critical point is reached about three $e$-foldings later for $c_1=13$.

Fourth, we found that the total duration of inflation can nevertheless decrease, by $1.16$ and $1.11$ $e$-foldings for BP2 and BP5, respectively. It is a consequence of the two-stage structure of hybrid inflation: the duration of the waterfall depends logarithmically on the amplitude with which the waterfall field enters the tachyonic stage, and in our solutions, this amplitude differs from that without the gauge field by a factor of $6$--$8$ in either direction. We attributed this change to the decaying oscillations of $\sigma$ in the valley, whose amplitude and phase at the critical point change when the friction delays the critical point. The force acting on the waterfall field plays a minor role, since the results for $c_2=-3$ and $c_2=-14$ are close to each other.

Finally, we showed that the burst at the end of the waterfall, which for $c_2=-14$ increases the energy fraction of the gauge field up to $\sim10^{-3}$, develops too late to affect the duration of inflation.

Our analysis has several limitations. The parameter set \eqref{eq:shape} predicts a blue-tilted spectrum of curvature perturbations and a large tensor-to-scalar ratio; therefore, it serves as a test bed rather than a realistic model. Moreover, for some of the benchmark points, the electric field is still strong when the CMB scales leave the horizon, whereas the curvature perturbations and non-Gaussianity sourced by such a field are tightly constrained by the CMB data. The waterfall was treated classically, although the classical value of $\sigma$ at the critical point is much smaller than its quantum fluctuations. In addition, we assumed that the gauge field is in the vacuum state at $\phi_0$, i.e., that the coupling is switched on at this moment. For the benchmark points, the electric spectrum in the valley is red-tilted and dominated by the modes that left the horizon at the beginning of the evolution; therefore, gauge-field production in the valley, including the onset of backreaction and the shift $\Delta N_c$, depends on this choice.
Finally, we neglected the Schwinger effect, which damps strong electric fields \cite{Kobayashi:2014zza,Sobol:2018djj,Sobol:2019xls,Gorbar:2021rlt} (for a dark photon, it is present only if the dark sector contains light charged particles), and restricted the analysis, including the constraints on the coupling constants, to the inflationary stage, since the dynamics of the fields after inflation depends on reheating.

The most important extension of this work concerns perturbations, since the gauge field sources curvature and isocurvature perturbations of both scalar fields. It would be interesting to study these effects consistently, taking into account the stochastic seed of the waterfall field and using parameter sets compatible with the CMB data \cite{Kallosh:2022ggf,Braglia:2022phb}. We leave this for future work.

\begin{acknowledgements}
S.\,I.\,V. is grateful to Prof. Ruth Durrer for her support, useful discussions, and kind hospitality at the University of Geneva where most of this work was done.
The work of A.~V.~L. was supported by the Ministry of Education and Science of Ukraine within the initiative research project ``Current Problems of Astronomy, Astrophysics, High-Energy Physics, Cosmology, and Nuclear Physics'' at Taras Shevchenko National University of Kyiv (Project No. 26IF023-01).
The work of O.~O.~S. was funded by the Deutsche Forschungsgemeinschaft (DFG, German Research Foundation) --- project number 565969529. The work was partially supported by the project ``Search for dark matter and particles beyond the Standard Model'' of the Ministry of Education and Science of Ukraine 25BF051-01.
\end{acknowledgements}

\begin{articlestatement}{Competing interests}
The authors have no competing interests to declare that are relevant to the content of this article.
\end{articlestatement}

\begin{articlestatement}{Data Availability Statement}
The numerical codes used in this work and the data underlying the figures are available from the corresponding author upon reasonable request.
\end{articlestatement}

\begin{articlestatement}{AI disclosure}
Generative AI (Claude, developed by Anthropic) was used to assist with code debugging, improving the visual presentation of figures, verifying bibliographic information, and editing the manuscript for clarity and style. The authors have carefully reviewed all AI-generated or AI-assisted outputs and take full responsibility for the accuracy of all results, interpretations, and statements presented in the manuscript.
\end{articlestatement}

\appendix
\makeatletter
\@addtoreset{equation}{section}
\renewcommand{\theequation}{\@Alph\c@section.\@arabic\c@equation}
\makeatother

\section{Boundary terms}\applabel{app:boundary}

In this Appendix, we outline the derivation of the boundary terms \eqref{eq:bound-E}--\eqref{eq:bound-B}. In terms of the variable $z=k\eta$ and in the quasi-de Sitter approximation, $aH\simeq-1/\eta$, the mode equation \eqref{eq:mode-eq} takes the form
\begin{equation}
	\label{eq:mode-z}
	\frac{\partial^{2}\cA_{\lambda}}{\partial z^{2}}+\Big(1-\frac{\varsigma}{z^{2}} \Big)\cA_{\lambda}=0,
\end{equation}
with $\varsigma$ defined in Eq.~\eqref{eq:kh}. Deep inside the horizon, $z\to-\infty$, its solution must match the Bunch-Davies vacuum \cite{Bunch:1978yq},
\begin{equation}
	\label{eq:BD}
	\cA_{\lambda}\simeq\frac{1}{\sqrt{2k}}\,e^{-iz}.
\end{equation}
Close to horizon crossing, $\varsigma$ can be treated as a constant, $\varsigma\simeq\varsigma(t_{\mathrm h})$. Then, the solution of Eq.~\eqref{eq:mode-z} that satisfies condition \eqref{eq:BD} has the form
\begin{align}
	\cA_{\lambda}&=\frac{1}{\sqrt{2k}}\,W_{0,\mu}(2iz) \nonumber\\
	&=\sqrt{\frac{\pi (-z)}{4k}}\;\exp\!\Big[i\Big(\frac{\mu}{2}+\frac{1}{4} \Big)\pi\Big]\,H^{(1)}_{\mu}(-z),\nonumber\\
	\mu&=\sqrt{\frac{1}{4}+\varsigma(t_{\mathrm h})}\,,
	\label{eq:A-Hankel}
\end{align}
where $W_{\kappa,\mu}$ is the Whittaker function. In the same approximation, $\dot f/f=f_1 H$, and Eq.~\eqref{eq:D-def} gives $\cD_\lambda=\partial_z\cA_\lambda+(f_1/z)\cA_\lambda$. Introducing $x=-z$, we get
\begin{align}
	\cD_{\lambda}={}&\frac12\sqrt{\frac{\pi x}{4k}}\;e^{i(\mu/2+1/4)\pi}\Big[\Big(1-\frac{\tfrac12+f_{1}}{\mu}\Big)H^{(1)}_{\mu+1}(x) \nonumber\\
	&-\Big(1+\frac{\tfrac12+f_{1}}{\mu}\Big)H^{(1)}_{\mu-1}(x) \Big].
	\label{eq:D-Hankel}
\end{align}
Let $X$ be one of the bilinear functions \eqref{eq:EGB-def} with the spectral decomposition
\begin{equation}
	\label{eq:X-spec}
	X=\int_{0}^{\kh(t)}\frac{dk}{k}\,\frac{dX}{d\ln k}.
\end{equation}
It depends on time for two reasons: its spectral density evolves, and the upper integration limit grows. The first effect is taken into account by the left-hand sides of Eqs.~\eqref{eq:GEF-E}--\eqref{eq:GEF-B}, while the second one leads to the boundary term
\begin{equation}
	\label{eq:X-boundary}
	\big[\dot{X}\big]_{b}= \frac{d \ln \kh}{d t}\,\left. \frac{dX}{d\ln k}  \right|_{k=\kh(t)}.
\end{equation}
Substituting the spectral densities that follow from Eqs.~\eqref{eq:spec-E}--\eqref{eq:spec-B} and the mode functions \eqref{eq:A-Hankel} and \eqref{eq:D-Hankel} taken at $x=x_{\mathrm h}=\kh/(aH)$, we arrive at Eqs.~\eqref{eq:bound-E}--\eqref{eq:bound-B}.

\section{Explicit expressions for the horizon scale}\applabel{app:formulas}

In this Appendix, we present the explicit expressions that determine the horizon scale $\kh$. Here, we set $\Mpl=1$. The derivatives of potential \eqref{eq:V} read
\begin{align}
\frac{\partial V}{\partial \phi} &= (m^2 + g^2 \sigma^2)\, \phi,\\
\frac{\partial V}{\partial \sigma} &= (\lambda \sigma^2-M^2 + g^2 \phi^2)\, \sigma,\displaybreak[0]\\
\frac{\partial^{2} V}{\partial \phi^{2}} &= m^2 + g^2 \sigma^2,\\
\frac{\partial^{2} V}{\partial \sigma^{2}} &= 3\lambda \sigma^2-M^2 + g^2 \phi^2,\\
\frac{\partial^{2} V}{\partial \phi \,\partial \sigma} &= 2 g^2 \phi\, \sigma .
\end{align}
For the coupling function \eqref{eq:f}, we have
\begin{align}
	F\equiv\frac{\dot{f}}{f}&=c_{1}\dot{\phi}+2c_{2}\,\sigma\dot{\sigma},\\
	\frac{\ddot f}{f}&=F^2+c_1\ddot\phi+2c_2\dot\sigma^2+2c_2\sigma\ddot\sigma .
\end{align}
The horizon scale, $\kh=a\sqrt{|Q|}$, is determined by the quantity $Q\equiv(\ddot f+H\dot f)/f=\varsigma H^2$. Eliminating $\ddot\phi$ and $\ddot\sigma$ by means of Eqs.~\eqref{eq:KG-phi} and \eqref{eq:KG-sigma}, we obtain
\begin{align}
	Q={}&F^{2}-2HF+2c_{2}\dot{\sigma}^{2}-c_{1}\frac{\partial V}{\partial \phi}-2c_{2}\,\sigma\frac{\partial V}{\partial \sigma} \nonumber\\
	&+\big(c_{1}^{2}+4c_{2}^{2}\sigma^{2}\big)\big(\cE^{(0)}-\cB^{(0)}\big).
	\label{eq:Q-explicit}
\end{align}
The last term is the contribution of backreaction. The rate $d\ln\kh/dt=H+\dot Q/(2Q)$, which enters the boundary terms, is obtained by differentiating Eq.~\eqref{eq:Q-explicit} and using the equations of motion once more. Since $\dot\cE^{(0)}$, $\dot\cB^{(0)}$, and $\dot H$ themselves contain the boundary terms, which are proportional to $d\ln\kh/dt$, the resulting relation is linear in $d\ln\kh/dt$ and can be solved for it algebraically.

\section{Numerical implementation}\applabel{app:numerics}

In this Appendix, we describe the details of the numerical implementation. All calculations are performed with Wolfram Mathematica in Planck units, $\Mpl=1$, with the cosmic time as the evolution variable.

The Friedmann equation \eqref{eq:Friedmann}, the Klein-Gordon equations \eqref{eq:KG-phi} and \eqref{eq:KG-sigma}, the truncated chain \eqref{eq:GEF-E}--\eqref{eq:GEF-B}, and the equation for $\psi\equiv\ln\kh$ described below are integrated with \texttt{NDSolve}. Only the relative error is controlled (\texttt{AccuracyGoal}~$\to\infty$ for the background and \texttt{AccuracyGoal}~$\to1000$ for the full system). This is essential for two reasons. First, the waterfall field decreases to $\sim10^{-26}\,\Mpl$ before the critical point, and its value there determines the duration of the waterfall logarithmically. Second, the bilinear functions of order $n$ scale as $\mu^{n+4}$ and are extremely small in Planck units for $\mu=10^{-5}\,\Mpl$.

The running maximum in Eq.~\eqref{eq:kh} is implemented as a differential equation for $\psi$. Introducing $\Delta\equiv\ln(a\sqrt{|Q|})-\psi$ and the switch $S=[1+\tanh(10^{4}\Delta)]/2$, we write it in the form
\begin{align}
	\dot\psi&=\frac{S\,\max\!\big[\,r_0+2\mu\max(\Delta,0),\,0\big]}{\max(1-S\,\kappa,\,0.1)} ,\nonumber\\
	r_0&=H+\Re\frac{\dot Q_0}{2Q+i\,10^{-4}F^{2}} ,
	\label{eq:psi-dot}
\end{align}
where $\dot Q_0$ is the time derivative of $Q$ computed analytically from Eq.~\eqref{eq:Q-explicit} without the boundary terms, $\kappa\dot\psi$ is the contribution of the boundary terms to $\dot Q/(2Q)$, and the term $i\,10^{-4}F^{2}$ with $F=\dot f/f$ regularizes the denominator near the zeros of $Q$. The relaxation term $2\mu\max(\Delta,0)$ keeps $\psi$ close to $\ln(a\sqrt{|Q|})$ while the latter grows; its rate is proportional to $\mu$, so that the whole scheme is invariant under rescaling \eqref{eq:scaling}.

The scalar fields start from values \eqref{eq:ini}, and the bilinear functions are initialized with the vacuum contributions of the modes with $k<\kh(0)$ multiplied by $10^{-3}$, so that the gauge field starts in the vacuum state of the modes with $k>\kh(0)$. For every benchmark point, we solve the system for the truncation orders $n_{\max}=11$, $21$, and $41$ (for BP3 and BP5, only for $21$ and $41$). The solutions for $n_{\max}=21$ and $41$ coincide: their energy densities differ by at most $0.02\%$ for $c_2=-3$ and $0.5\%$ for $c_2=-14$ (in the burst at the end of inflation), and the values of $\ddot a a/\dot a^{2}$ at a fixed moment near the end of inflation differ by less than $7\times10^{-4}$. The lowest order, $n_{\max}=11$, is sufficient for $c_2=-3$ but not for the burst at $c_2=-14$.

The mode equations \eqref{eq:AD-system} are solved on the background of the GEF solution with backreaction (for BP1, on the background without the gauge field). A mode with momentum $k=e^{6}\kh(t_i)$ starts in the Bunch-Davies state at the moment $t_i$. The starting moments form a grid with the step $0.0025\,t_e$, where $t_e=1.906\times10^{7}\,\Mpl^{-1}$, which begins at $t=0$ for BP1 and at $0.005\,t_e$ for the other points. The mode functions are integrated with \texttt{NDSolve}, the spectra are evaluated at the moments separated by $0.005$ of the integration interval, and the energy densities are obtained by integrating spectra \eqref{eq:rho-modes} over $\ln k$ from $\kh(0)$ to $\kh(t)$. Since the modes with $k<e^{6}\kh(0)$ are not computed, this set of modes is complete only where the spectra are blue-tilted, and the comparison with the GEF in Sect.~\ref{sec:benchmarks} is restricted accordingly.

The estimate shown in Fig.~\ref{fig:plane} is obtained with the same code in the test-field approximation. Namely, the functions $\cE^{(0)}$, $\cB^{(0)}$, and $\cG^{(1)}$ are multiplied by $10^{-20}$ wherever they act on the background, i.e., in the Friedmann and Klein-Gordon equations and in $Q$ and its derivative, so that the background coincides with the solution without the gauge field. In these runs, we use $n_{\max}=21$ and \texttt{AccuracyGoal}~$\to200$; for $(c_1,c_2)=(12,-14)$, the ratios \eqref{eq:Rratio} obtained with $n_{\max}=41$ differ by at most $0.03\%$. The grid consists of the points with $c_1=-3$, $0$, $4$, $8$, $10$, $11$, $11.5$, $11.75$, $12$, $12.25$, $12.5$, $13$ and $c_2=0$, $-4$, $-8$, $-11$, $-12$, $-13$, $-13.5$, $-14$, $-14.5$, $-15$, $-16$, $-17$ that lie in region \eqref{eq:SC-wedge}. For $c_1=0$, the integration did not reach the end of inflation, and we do not use these points (for $c_1=0$, the ratio $R_\phi$ vanishes identically, and $R_\sigma$ depends on $c_1$ only weakly). The contours are found by interpolating the logarithms of the ratios between the grid points.


\providecommand{\href}[2]{#2}\begingroup\raggedright\endgroup

\end{document}